\documentclass{aa}  
\usepackage{float}
\usepackage{xcolor}
\usepackage{graphicx}
\usepackage{txfonts}
\usepackage{lipsum}
\usepackage{subcaption}         
\usepackage{lscape}           
\usepackage{placeins}           
\usepackage[dvipsnames]{xcolor}
\usepackage{hyperref}

\begin{document}

   \title{EP-FXT X-ray characterization of two gravity-selected clusters with weak ICM signatures for their mass}

   \author{ Y. Tang\inst{1,2}\email{tangying@ihep.ac.cn}
   \and S. Andreon\inst{3}\corrauth{stefano.andreon@inaf.it}       
   \and S.M. Jia\inst{2}\corrauth{jiasm@ihep.ac.cn}
   \and H.H. Zhao\inst{1}\corrauth{zhaohh@njnu.edu.cn}
   \and C.K. Li\inst{2}\email{lick@ihep.ac.cn}
   \and M. Radovich\inst{4}\email{mario.radovich@inaf.it}
   \and \\ Y. Chen\inst{2}\email{ychen@ihep.ac.cn}
   \and S.S. Weng\inst{1}\email{wengss@njnu.edu.cn}
   \and H. Feng\inst{2}\email{hfeng@ihep.ac.cn}
   \and S.N. Zhang\inst{2}\email{zhangsn@ihep.ac.cn}
}

  \institute{School of Physics and Technology, Nanjing Normal University, Nanjing, 210023, Jiangsu, China
  \and State Key Laboratory of Particle Astrophysics, Institute of High Energy Physics, Chinese Academy of Sciences, Beijing 100049, China
  \and INAF–Osservatorio Astronomico di Brera, via Brera 28, 20121, Milano, Italy
  \and INAF-Osservatorio Astronomico di Padova, vicolo dell'Osservatorio 5, 35122 Padova, Italy}

   \date{Received September 30, 20XX}

  \abstract
   {Most current knowledge of galaxy-cluster thermodynamic properties comes from intracluster medium (ICM)-selected samples. In contrast, the thermodynamic properties of non-ICM-selected clusters remain poorly explored, and X-ray follow-up observations of such systems are even scarcer.}
   {We present EP-FXT X-ray data for two gravity-selected clusters, O19 and O28. We investigate their thermodynamic and morphological properties and assess whether they follow the scaling relations defined based on ICM-selected clusters.}
   {Based on the EP-FXT observations, we measured X-ray morphological parameters for O19 and O28 to assess their dynamical states. We performed spectral fitting in different radial regions to derive the luminosities and projected temperature profiles. We then compared the X-ray properties of the two clusters with scaling relations defined by ICM-selected cluster samples.}
   {Both clusters are dynamically disturbed, show X-ray emission that is not co-centred with the galaxy distribution, and are X-ray faint for their mass compared with X-ray-selected clusters, although neither lies among the most morphologically extreme systems.  The \(L_{\rm X}-Y_{500}\) comparison shows that O28 is underluminous for its integrated Compton-\(Y\), whereas O19 is broadly consistent with the mean relation, suggesting that its low \(L_{\rm X}\) is accompanied by a similarly low Sunyaev--Zel'dovich (SZ) signal. The temperature profile of O19 is unusually low for its mass, compared to an SZ-selected sample. The comparison with \(T-M_{\rm WL}\) samples with weak-lensing masses also shows that O19 has a low temperature for such a high mass, while O28 tends towards the low-temperature side but is less extreme. As expected, both clusters lie on the \(L_{\rm X}-T\) scaling relation.}
   {Follow-up X-ray observations of two shear-selected clusters with weak ICM signatures, and therefore under-represented in ICM-selected surveys, revealed dynamically disturbed systems with thermodynamic properties that challenge the prevailing picture derived from ICM-selected samples.}


   \maketitle

   \nolinenumbers

\section{Introduction}
Most of what we know about the thermodynamic properties of the intracluster medium (ICM) comes from galaxy cluster samples selected through X-ray emission or the Sunyaev--Zel'dovich (SZ) effect. These samples are selected through the ICM itself, although the ICM only constitutes a minor fraction of the total cluster mass. Consequently, studies of ICM observables such as X-ray luminosity, temperature, gas pressure, and Compton-\(Y\) are potentially affected by selection effects. At fixed mass, systems with stronger X-ray or SZ signals are more likely to be detected and included in observational samples than clusters with faint or diffuse emission \citep[e.g.][]{Stanek2006,Pacaud2007,Vikhlinin2009,Andreon2011,Andreon2016,Andreon2024}. Although SZ selection is often regarded as less sensitive to such biases because simulations predict a relatively tight correlation between Compton-\(Y\) and cluster mass \citep[e.g.][]{Motl2005,Nagai2006,Angulo2012}, recent observations indicated that SZ-selected samples might also miss part of the cluster population \citep[e.g.][]{Planck2016,Orlowski2021,Andreon2019,Andreon2024,Andreon2025b}. Therefore, scaling relations and thermodynamic properties derived from ICM-selected samples might not fully represent the underlying cluster population.

\begin{figure*}
  \sidecaption
  \hbox{\includegraphics[trim=20 5 20 5,clip,width=6cm]{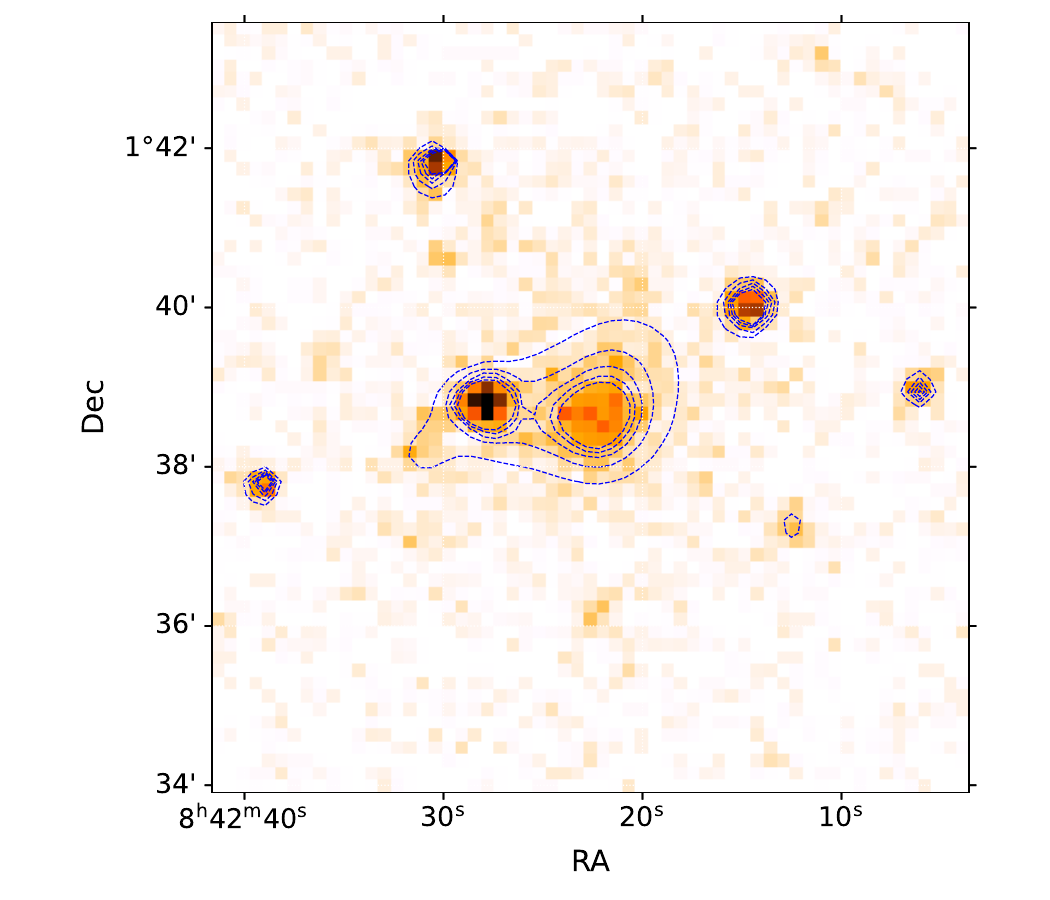}\includegraphics[trim=20 5 20 5,clip,width=6cm]{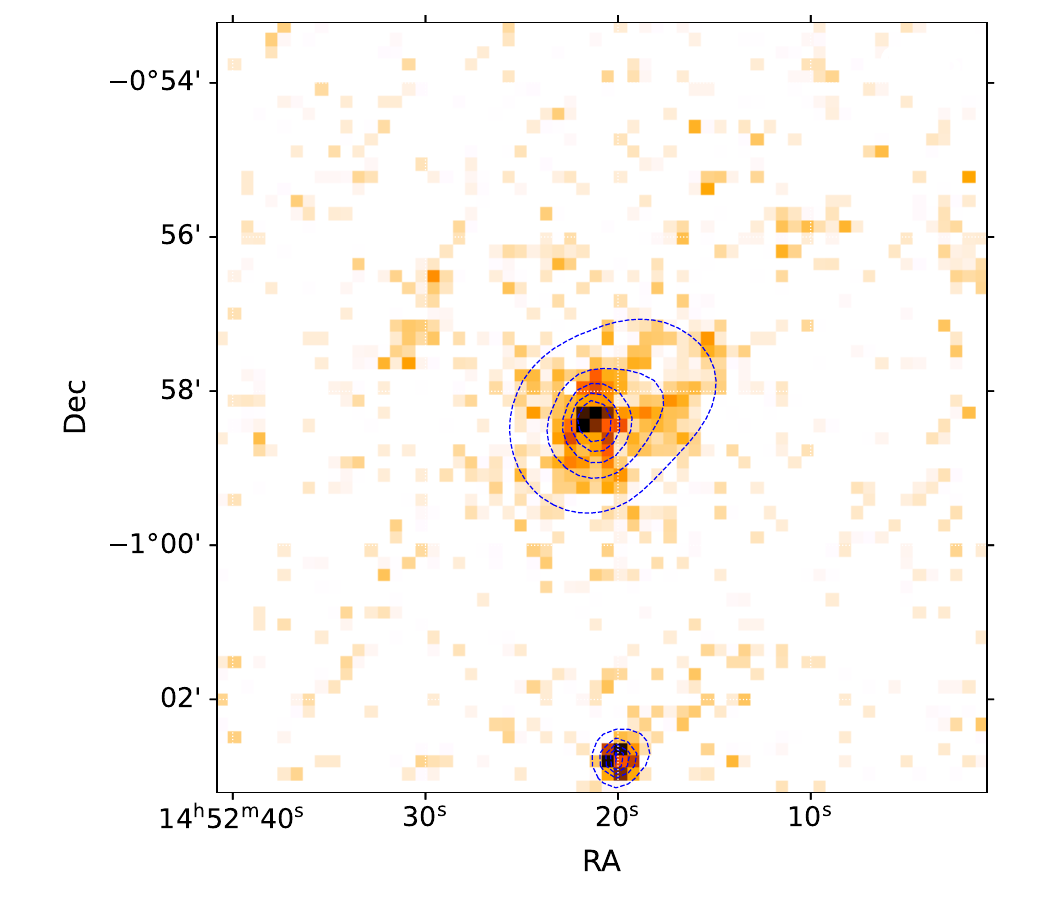}}
  \caption{
  EP-FXT X-ray images of O19 (left) and O28 (right) in the 0.5--2 keV band, with dashed blue X-ray surface brightness contours overlaid.}
  \label{fig:net_o19o28_stacked}
\end{figure*}

\begin{figure*}
  \sidecaption
  \hbox{\includegraphics[trim=40 20 90 60,clip,width=6cm]{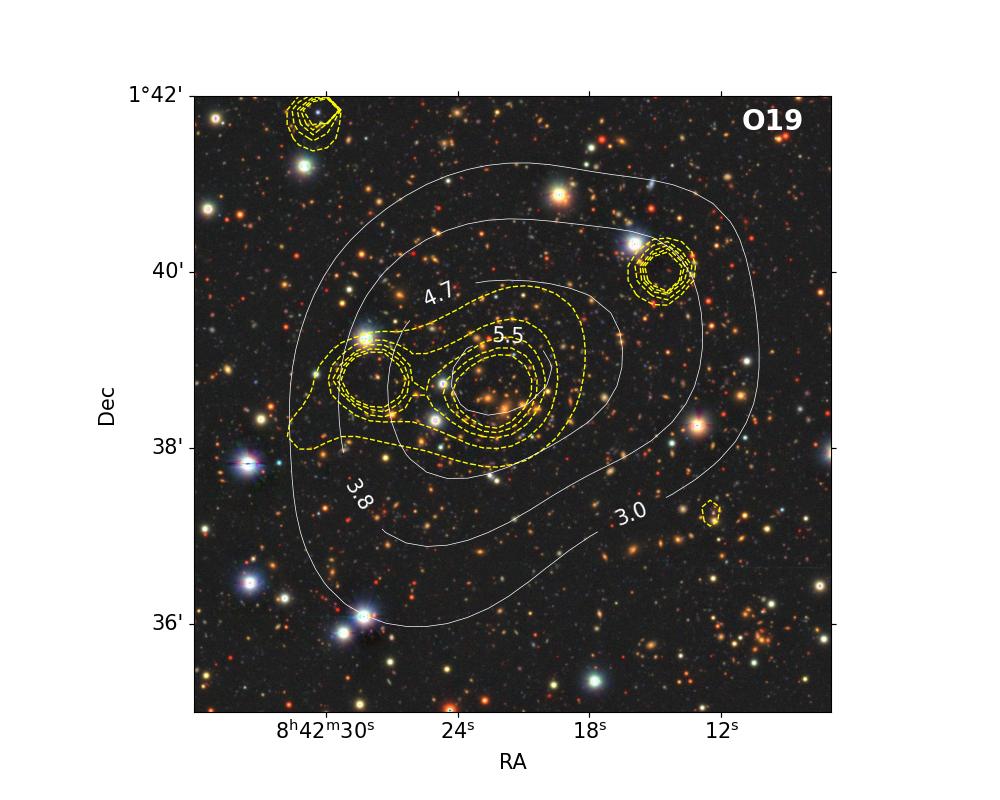}\includegraphics[trim=40 20 90 60,clip,width=6cm]{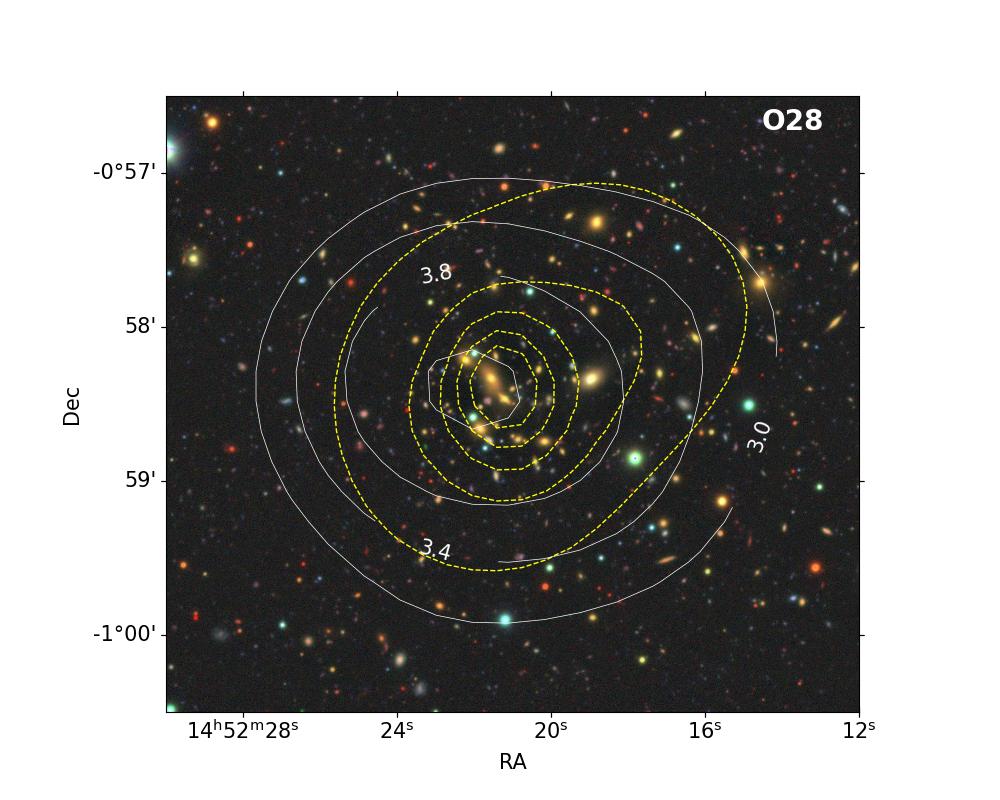}}
  \caption{
  True-colour (\(grz\)) HSC images of O19 (left) and O28 (right), overlaid with weak-lensing \(S\)-map contours in white and X-ray contours in yellow. The weak-lensing \(S\)-map is used as a proxy for the signal-to-noise ratio and is convolved with a Gaussian filter of \(\sigma=2~\mathrm{arcmin}\) for display purposes.}
  \label{fig:massXmap}
\end{figure*}

A growing body of evidence suggests the existence of a population of clusters with unusually low X-ray luminosity, surface brightness, temperature, pressure, or Compton-\(Y\) signal for their mass \citep{Dietrich2009,Andreon2016,Andreon2017,Andreon2019,Andreon2022,Bigwood2024,Hadzhiyska2025,Dicker2020,DiMascolo2020,Sayers2023}. Some of these systems appear as extreme outliers with respect to scaling relations calibrated on traditional X-ray-selected samples. For example, the low surface brightness cluster CL2015 has a core-excised X-ray luminosity that lies approximately $12\sigma$ below the mean $L_{\rm X}$--$M$ relation derived from an X-ray-selected sample \citep{Pratt2009} while being only about $1.5\sigma$ below the relation derived from a sample selected independently of X-ray luminosity \citep{Andreon2019}. The same system exhibits an unusually low concentration, a depressed pressure profile, and a Compton-\(Y\) signal lower than expected for its mass by roughly a factor of three \citep{Andreon2019}. These systems demonstrate that clusters with low luminosity or low pressure are not merely the tail of a population that is well represented in current catalogues, but might instead constitute a population that is systematically underrepresented by ICM-based selection.

The effect of this missing population depends on the observable under consideration. Cluster samples selected independently of ICM properties reveal a substantial scatter in mass-related scaling relations. In particular, the $M_{500}$--$T$ relation displays a scatter of $0.20\pm0.03$ dex at fixed mass, and the cluster location in this plane correlates with X-ray surface brightness \citep{Andreon2022}. In contrast, the $L_{\rm X}$--$T$ relation remains comparatively tight \citep{Andreon2022}. These results indicate that systems with a low surface brightness can significantly broaden relations involving total mass, such as $L_{\rm X}$--$M$, $T$--$M$, and potentially $Y$--$M$, while having a weaker effect on relations involving ICM observables alone.

The abundance of this population has also been quantified directly. Based on the mean X-ray surface brightness within the central $300\,{\rm kpc}$, $\mu_{300}$, clusters with a low surface brightness were found to account for approximately one-quarter of a nearby cluster sample selected independently of ICM properties \citep{Andreon2024}. In contrast, almost no such systems are present in X-ray-selected samples based on the X-ray Multi-Mirror Mission (\textit{XMM-Newton}) XXL-100 survey and the full-depth eROSITA Final Equatorial-Depth Survey (eFEDS), despite covering the mass and redshift ranges where these clusters are known to exist \citep{Andreon2024}. Comparisons with the Atacama Cosmology Telescope (ACT) SZ-selected cluster sample further suggest that SZ selection is also incomplete, lacking not only systems with the lowest surface brightness, but even part of systems with an intermediate surface brightness \citep{Andreon2024}. These findings imply that the observed scarcity of such clusters in current catalogues is more likely a consequence of survey selection and sensitivity than an intrinsic rarity of the systems themselves.

To investigate thermodynamic cluster properties without introducing ICM-related selection effects, samples selected through gravitational observables are required. Weak gravitational lensing identifies clusters through the distortion they induce in the shapes of background galaxies and is therefore more directly related to the total cluster mass than to the thermodynamic state of the gas \citep[e.g.][]{Bartelmann2001,Giles2015,Miyazaki2018,Andreon2025a,Andreon2025b}. Weak-lensing-selected samples therefore provide a powerful complement to X-ray- and SZ-selected catalogues.

Previous studies of weak-lensing-selected clusters have already highlighted the importance of such samples. X-ray observations of ten Subaru weak-lensing-selected clusters showed that although their $L_{\rm X}$--$T$ relation is broadly consistent with that of X-ray-selected samples, they are offset in the $L_{\rm X}$--$M$ plane and are predominantly dynamically unrelaxed \citep{Giles2015}. \citet{Giles2015} also noted that the apparent offset may be explained by Eddington bias arising from the steep halo mass function. This interpretation was subsequently quantified by \citet{Chen2020}, who found that the offset largely disappeared when this effect was taken into account. More recent work based on weak-lensing-selected clusters identified systems with unusually low X-ray luminosities, low electron densities, low pressure profiles, and low Compton-\(Y\) signals for their mass \citep{Andreon2025a}. Likewise, \citet{Chen2025} constructed and characterized a shear-selected cluster sample from the Hyper Suprime-Cam (HSC) Subaru Strategic Program, including its selection function and mass--observable relation, while \citet{Ramos_Ceja_2022} compared HSC shear-selected clusters with X-ray-selected eFEDS systems in the same survey footprint and found broadly consistent X-ray luminosity--mass relations and dynamical properties. Collectively, these studies demonstrated that weak-lensing-selected samples provide an essential and complementary view of the cluster population.

In this context, a gravity-selected sample of 13 intermediate-redshift clusters was assembled from the shear-peak catalogue of \citet{Oguri2021}. The sample was selected on the basis of the weak-lensing signal-to-noise ratio and lies within the overlap of the HSC weak-lensing survey and ACT Compton-\(Y\) maps \citep{Oguri2021,Andreon2025b}. Because the clusters were not selected through their X-ray or SZ properties, their distribution in the $Y$--$M$ plane is not directly affected by selection on Compton-\(Y\). The resulting sample was found to be poorly described by the Compton-\(Y\)--mass relation derived from traditional ICM-selected samples, suggesting the existence of a population of clusters with unusually low Compton-\(Y\) for their mass \citep{Andreon2025b}. Of the systems studied so far, O19 is currently the clearest representative of this low-Compton-\(Y\) population.

The same gravity-selected sample was subsequently used to investigate the relation between optical richness, weak-lensing mass, and Compton-\(Y\) \citep{Andreon2026}. An extremely tight relation between red-sequence richness and weak-lensing mass was found, with an intrinsic scatter of approximately 0.05 dex. The tightness of the richness--mass relation supports the reliability of the weak-lensing mass measurements and strengthens the interpretation that O19 is a genuine outlier in the Compton-\(Y\)--mass plane. In contrast, the relation between richness and Compton-\(Y\) remains poorly constrained \citep{Andreon2026}. The O19 mass measurement was confirmed by independent weak-lensing \citep{Andreon2025b} and richness-based data \citep{Andreon2026}, while projection effects were ruled out using spectroscopic \citep{Andreon2025b} and photometric \citep{Andreon2026} data.

The two clusters studied in this work, O19 and O28, were drawn from the gravity-selected parent sample described above. O19 was selected because it is an outlier of the Compton-\(Y\)--mass relation, whereas O28 was selected because preliminary analyses of eROSITA observations indicated that it might be an outlier of the X-ray-luminosity--mass relation (Andreon et al., in preparation). These two systems therefore provide an opportunity to investigate the thermodynamic properties of clusters in detail that may belong to the population that is underrepresented in traditional ICM-selected samples. 

\begin{table}
\centering
\footnotesize
\setlength{\tabcolsep}{4pt}
\caption{Basic properties of the two clusters.}
\label{tab:r500_arcsec}
\renewcommand{\arraystretch}{1.2}
\begin{tabular}{lcccccc}
\hline
Cluster & RA & Dec & $z$ & $r_{500}$ & $\theta_{500}$ & $\log(M_{500}/M_\odot)$ \\
        & (J2000) & (J2000) & & (kpc) & (arcsec) & \\
\hline
O19 & 130.5909 &  1.6474 & 0.422 & 1208 & 218 & $14.89 \pm 0.11$ \\
O28 & 223.0843 & -0.9708 & 0.313 &  938 & 205 & $14.51 \pm 0.14$ \\
\hline
\end{tabular}
\tablefoot{
RA and Dec are the weak-lensing centres from \citet{Oguri2021}. The  weak-lensing $M_{500}$ values and their uncertainties are derived in Andreon et al. (in preparation) from the Markov chain Monte Carlo (MCMC) ($M_{200}$,$c_{200}$) chains in \citet{Andreon2026}.}
\end{table}

Table~\ref{tab:r500_arcsec} lists their basic properties. The RA and Dec columns give the catalogue cluster centres, corresponding to the weak-lensing centres from \citet{Oguri2021}, as listed by \citet{Andreon2026}. We used the Follow-up X-ray Telescope (FXT) on board \textit{Einstein} Probe (EP) to carry out X-ray follow-up observations of O19 and O28. We analyse their X-ray images, temperature structure, and morphological state, with the aim of testing whether the ICM properties of these two gravity-selected clusters show features that are difficult to capture in traditional ICM-selected samples. Throughout this paper, we assumed $H_0=70~{\rm km\,s^{-1}\,Mpc^{-1}}$, $\Omega_{\rm m}=0.3$, and $\Omega_\Lambda=0.7$.

\section{Data analysis}
\subsection{X-ray data reduction}
We reduced the EP-FXT observations of the O19 and O28 galaxy clusters with the FXT Data Analysis Software (FXTDAS) v1.30 package \citep{Zhao2025}. After running the standard \texttt{fxtchain} pipeline, we first combined the cleaned event files into a single event list (for each target), selecting events with grades 0--12 in the \(0.3\text{--}7.0~\mathrm{keV}\) band. The total effective exposure, combining FXT-A and FXT-B, is 50.7\,ks for O19 and 27.7\,ks for O28. Within a radius of \(3^{\prime}\), there are 749 net counts for O19 and 583 for O28 in the \(0.3\text{--}7.0~\mathrm{keV}\) band. 

For the imaging analysis, we selected events in the \(0.5\text{--}2~\mathrm{keV}\) band. Point sources were detected with \texttt{wavdetect}, and we masked pixels affected by them when calculating spectra or fluxes. For the morphological analysis, we filled the masked pixels using Chandra Interactive Analysis of Observations (CIAO) \texttt{dmfilth}. For display purposes, we applied \texttt{csmooth} with Gaussian kernels (\texttt{sigmin} = 3, \texttt{sigmax} = 5) to derive the contours. Figure~\ref{fig:net_o19o28_stacked} shows the resulting \(0.5\text{--}2~\mathrm{keV}\) images with the overlaid contours for O19 and O28. The point source 1.5 arcmin east of O19 has been generously masked in our analysis. Figure~\ref{fig:massXmap} shows the optical images of O19 and O28, with iso-weak-lensing contours shown in white and X-ray contours shown in yellow. Both clusters exhibit indications of dynamical disturbance as the X-ray and galaxy spatial distributions are offset, in O19 in the north-south direction, and in O28 in the east-west direction. These features are consistent with ongoing or recent merger activity. 

\subsection{Cluster morphology}
We measured three widely used morphological parameters, concentration index, centroid shift, and power ratio, and one additional parameter, morphological index, as detailed below. For the morphological measurements, the adopted centre depends on the parameter definition. The concentration parameter and power ratio were measured using the best-fitting centre of the point spread function (PSF)-convolved two-dimensional beta model, while the centroid shift was measured relative to the X-ray peak following its standard definition. 

\begin{figure*}[]
  \centering
  \includegraphics[width=\textwidth]{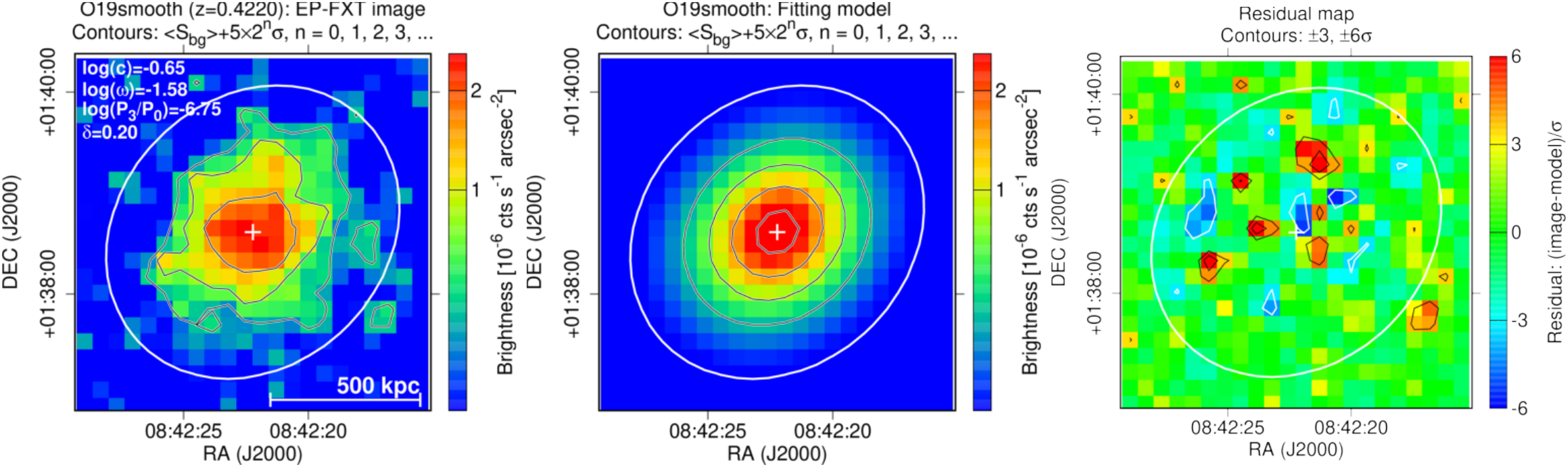}
  
  \vspace{0.4cm}
  
  \includegraphics[width=\textwidth]{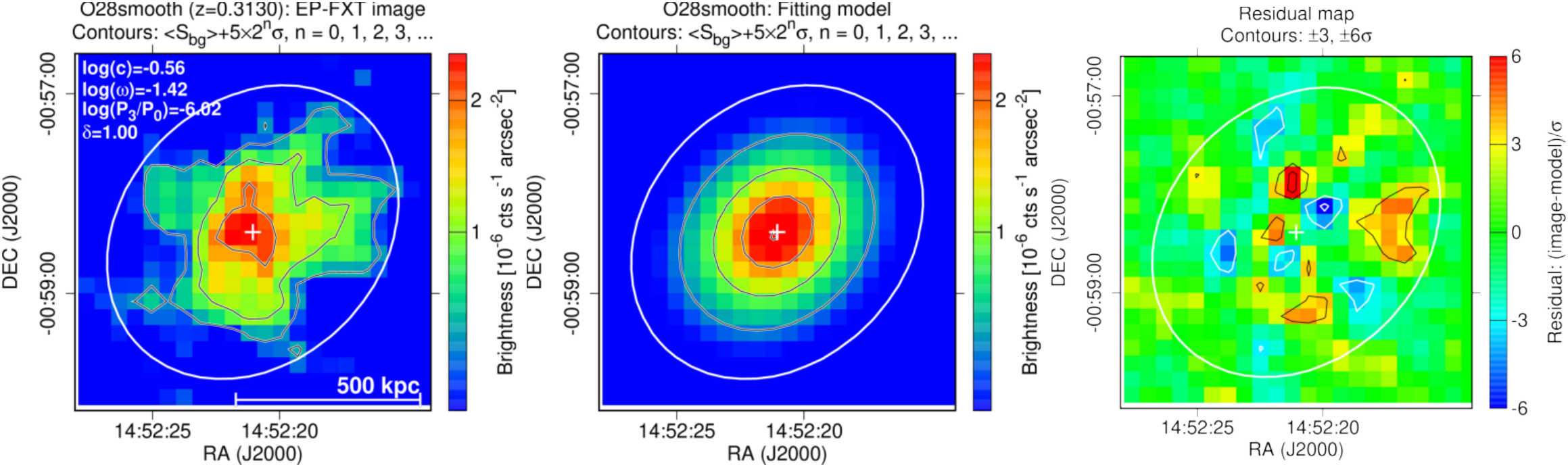}
  \caption{
  Observed X-ray images, PSF-convolved best-fit two-dimensional elliptical $\beta$-model images, and residual maps of O19 (top) and O28 (bottom). The white cross marks the centre of the best-fit elliptical $\beta$ model. The large white ellipse indicates the aperture used to calculate the morphological parameters, with elliptical semi-major axes of $94.5^{\prime\prime}$ for O19 and $96.0^{\prime\prime}$ for O28. These values are marked by the vertical dashed lines in the corresponding panels of Fig.~\ref{fig:profile_obs_vs_model}.
  }
  \label{fig:image_model_residual}
\end{figure*}

\begin{figure*}
  \sidecaption
  \hbox{\includegraphics[width=6cm]{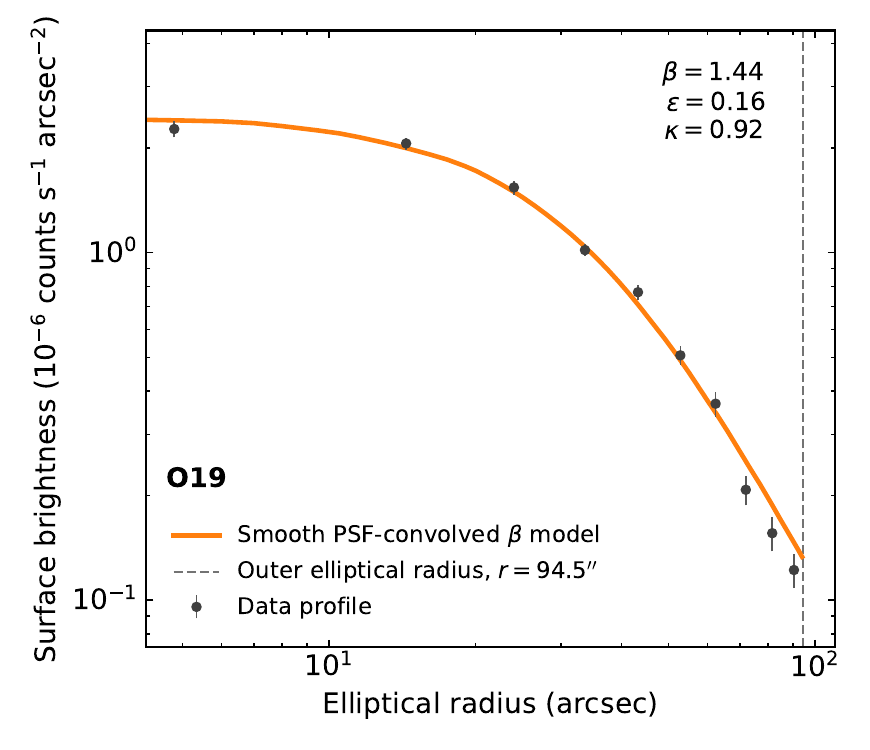}\includegraphics[width=6cm]{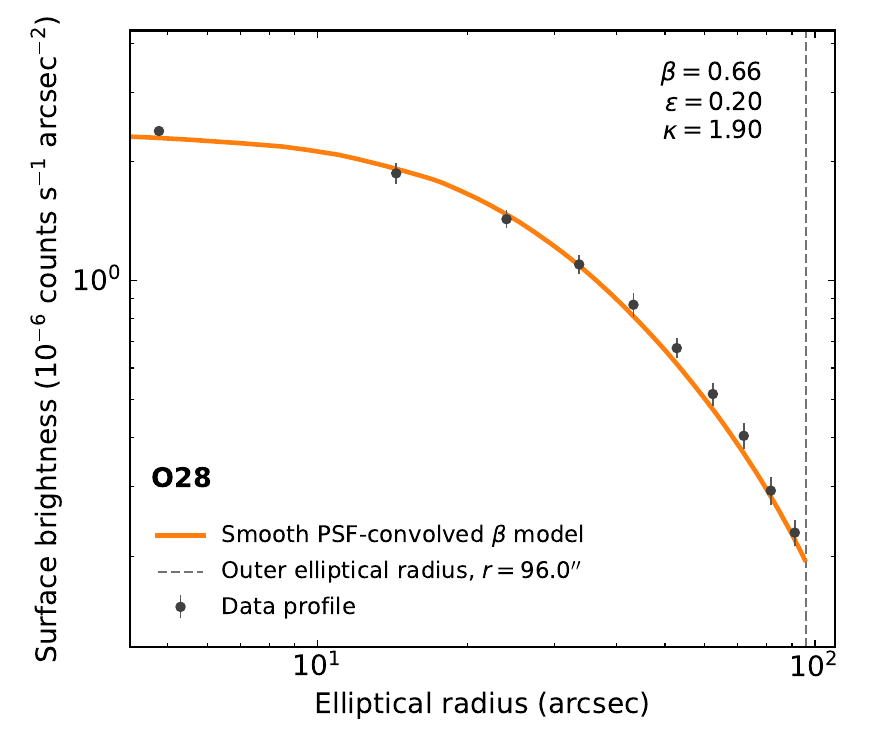}}
  \caption{
  One-dimensional elliptical background-subtracted surface brightness profiles of O19 (left) and O28 (right). The black points show the background-subtracted observed profiles. The solid orange lines show the corresponding PSF-convolved best-fit $\beta$-model profiles, extracted from the two-dimensional model images using the same profile-extraction procedure as for the data.}
  \label{fig:profile_obs_vs_model}
\end{figure*}

Following \citet{Santos2008} and \citet{Cassano2010}, the concentration parameter $c$ was defined as the ratio of the X-ray surface brightness measured within two circular apertures with radii of 100 and 500 kpc,
\begin{equation}
c=\frac{S(r<100~\mathrm{kpc})}{S(r<500~\mathrm{kpc})}.
\label{eq:c}
\end{equation}

Following \citet{Poole2006}, the centroid shift parameter $\omega$ was defined as the standard deviation of the projected separation between the X-ray peak and the model-fitted centre. This parameter was measured within a series of circular apertures centred on the X-ray peak, with radii increasing from $0.05R_{\rm ap}$ to $R_{\rm ap}$ in steps of $0.05R_{\rm ap}$ (see also \citealt{OHara2006}). It is defined as
\begin{equation}
\omega=
\left[
\frac{1}{n-1}
\sum_i
(\Delta_i-\langle\Delta\rangle)^2
\right]^{1/2}
\times
\frac{1}{R_{\rm ap}},
\label{eq:omega}
\end{equation}
where $\Delta_i$ is the distance between the X-ray peak and the model-fitted centre determined within the $i$th aperture, $\langle\Delta\rangle$ is the mean of all $\Delta_i$ values, and $R_{\rm ap}=500~\mathrm{kpc}$. With the above aperture sampling, $n=20$ \citep[e.g.,][]{Cassano2010,Cassano2013}.

Following \citet{Buote1995}, the power ratio $P_3/P_0$ is a dimensionless morphological parameter based on the two-dimensional multipole decomposition of the surface brightness distribution within a circular aperture of radius $R_{\rm ap}=500~\mathrm{kpc}$. For the full definition and formalism, we refer to \citet{Buote1995}.

Following \citet{Yuan2020}, we also used the morphology index $\delta$, which has the advantage of not requiring a known redshift and of not assuming circular symmetry. The morphology index was constructed from two adaptive image-based quantities. The first was the profile parameter $\kappa=(1+\epsilon)/\beta$, where $\epsilon$ and $\beta$ are the ellipticity and the power-law index derived from a PSF-convolved two-dimensional elliptical $\beta$-model fit. The second was the asymmetry factor $\alpha$, defined as
\begin{equation}
\alpha=
\frac{\sum_{x_i,y_i}\left[f_{\rm obs}(x_i,y_i)-f_{\rm obs}(x_i',y_i')\right]^2}
{\sum_{x_i,y_i}f_{\rm obs}^2(x_i,y_i)}
\times 100\%,
\label{eq:alpha}
\end{equation}
where $(x_i,y_i)$ and $(x_i',y_i')$ are a pair of pixels that are point-symmetric with respect to the centre $(x_0,y_0)$, and $f_{\rm obs}(x_i,y_i)$ denotes the observed X-ray flux at pixel $(x_i,y_i)$.

The morphology index $\delta$ is defined as a combination of $\kappa$ and $\alpha$,
\begin{equation}
\delta=0.68\log_{10}(\alpha)+0.73\kappa+0.21.
\label{eq:delta}
\end{equation}
This parameter can effectively separate relaxed and disturbed clusters in the $\kappa$--$\alpha$ parameter space. In general, clusters with $\delta>0$ are regarded as dynamically disturbed systems \citep{Yuan2020,Yuan2022}.

\begin{table}
\caption{Global X-ray properties of O19 and O28.}
\label{tab:global_properties}
\centering
\renewcommand{\arraystretch}{1.35}
\begin{tabular}{lcc}
\hline\hline
Parameter & O19 & O28 \\
\hline
$\log_{10}(c)$
& $-0.66 \pm 0.06$
& $-0.56 \pm 0.04$ \\

$\log_{10}(\omega)$
& $-1.58 \pm 0.10$
& $-1.42 \pm 0.04$ \\

$\log_{10}(P_{3}/P_{0})$
& $-6.75 \pm 0.36$
& $-6.02 \pm 0.36$ \\

$\delta$
& $0.20 \pm 0.01$
& $1.00 \pm 0.01$ \\

RA (X-ray peak, deg)
& 130.5942
& 223.0908 \\

Dec (X-ray peak, deg)
& 1.6443
& $-0.9743$ \\

$L_{300,\,0.2-2.3\,{\rm keV}}$
& $7.22 \pm 0.36$
& $3.83 \pm 0.24$ \\

$L_{0.1-2.4\,{\rm keV}}(<r_{500})$
& $16.57 \pm 1.01$
& $7.36 \pm 0.49$ \\

$L_{\mathrm{X,ce},\,0.5-2\,{\rm keV}}$
& $6.93 \pm 0.56$
& $3.28 \pm 0.26$ \\

$L_{0.5-2\,{\rm keV}}(<r_{500})$
& $10.10 \pm 0.61$
& $4.51 \pm 0.30$ \\

$L_{\rm bol}(<r_{500})$
& $23.93^{+1.49}_{-1.46}$
& $12.37^{+1.09}_{-0.99}$ \\
\hline
\end{tabular}
\tablefoot{
The X-ray peak coordinates were used as the centres of the spectral extraction regions.
All luminosities are given in units of \(10^{43}\ {\rm erg\ s^{-1}}\).
\(L_{300,\,0.2-2.3\,{\rm keV}}\) is measured within a fixed 300 kpc aperture in the rest-frame 0.2--2.3 keV band.
\(L_{0.1-2.4\,{\rm keV}}(<r_{500})\) and \(L_{\rm bol}(<r_{500})\) are measured within \(r_{500}\) in the rest-frame 0.1--2.4 keV and 0.01--100 keV bands, respectively.
\(L_{0.5-2\,{\rm keV}}(<r_{500})\) and \(L_{\mathrm{X,ce},\,0.5-2\,{\rm keV}}\) are the rest-frame 0.5--2 keV luminosities within \(r<r_{500}\) and \(0.15r_{500}<r<r_{500}\), respectively, centred on the X-ray peak.
The luminosity uncertainties correspond to the 68\% confidence ranges.
}
\end{table}

Using the parameters described above, we derived the morphological parameters of O19 and O28 listed in Table~\ref{tab:global_properties}. Figure~\ref{fig:image_model_residual} shows the EP-FXT images, the PSF-convolved best-fit two-dimensional elliptical $\beta$ models, and residual maps of O19 and O28. For each cluster, the residual map was obtained by subtracting the best-fit model image from the observed image.

\begin{figure*}
  \sidecaption
  \vbox{
    \hbox{\includegraphics[width=6cm]{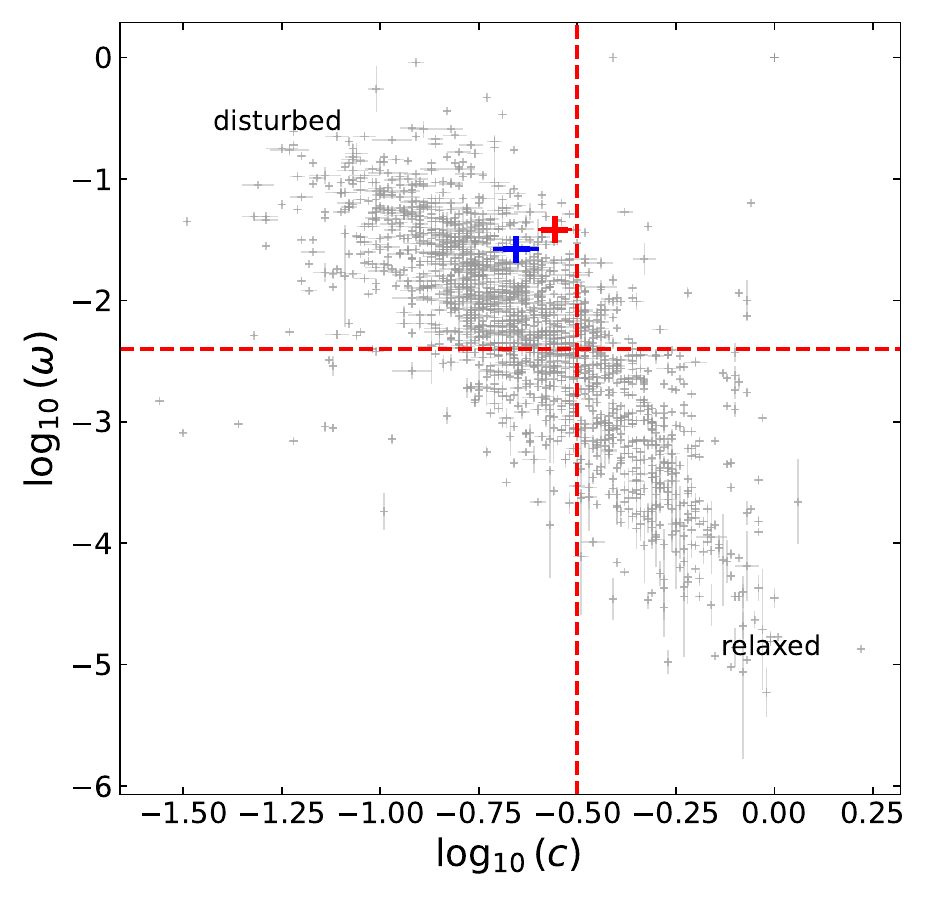}\includegraphics[width=6cm]{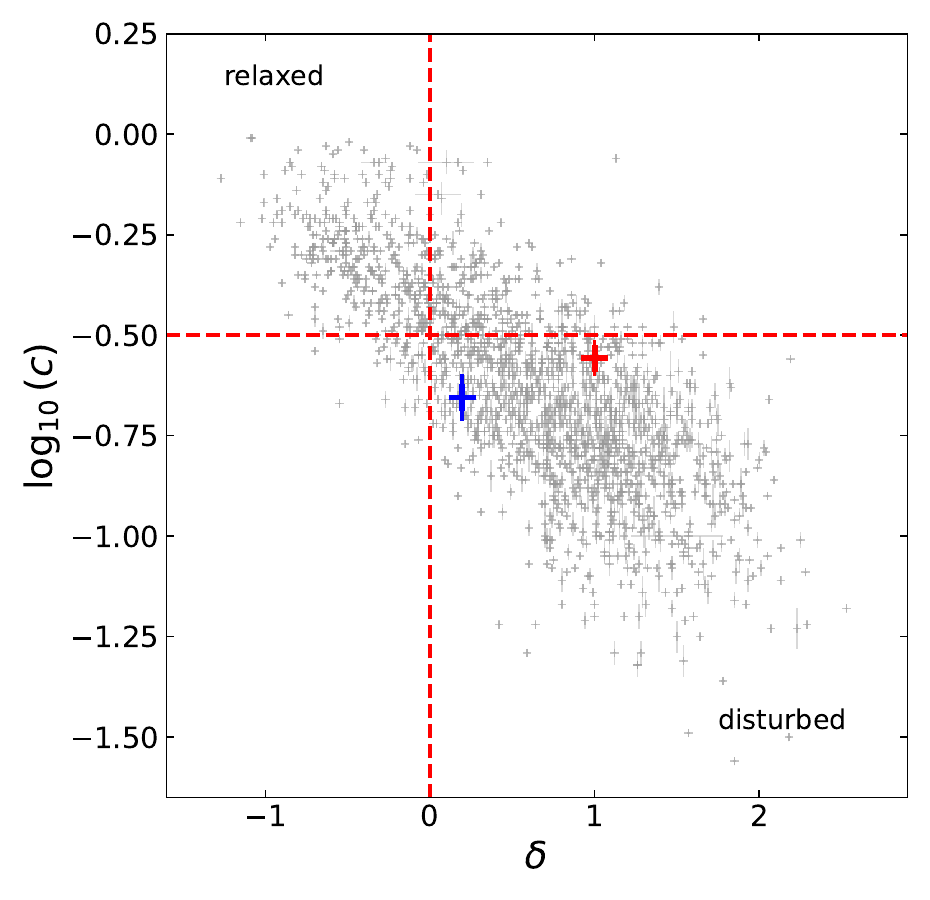}}
    \vspace{0.15cm}
    \hbox{\includegraphics[width=6cm]{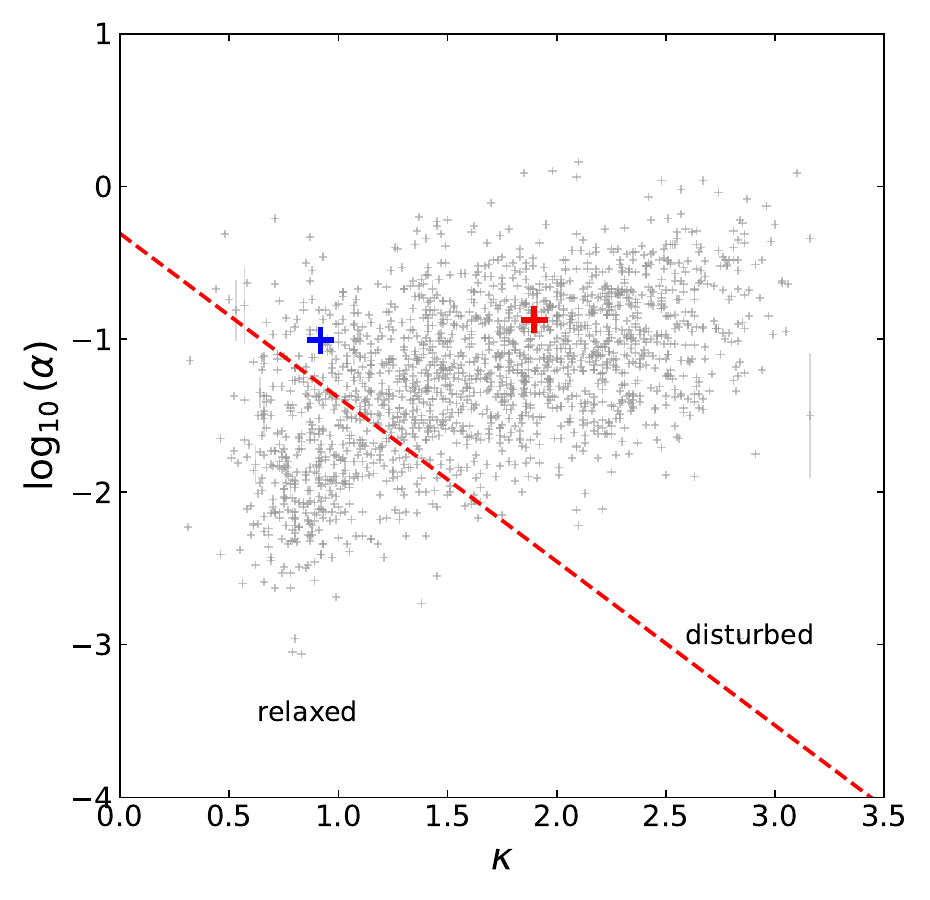}\includegraphics[width=6cm]{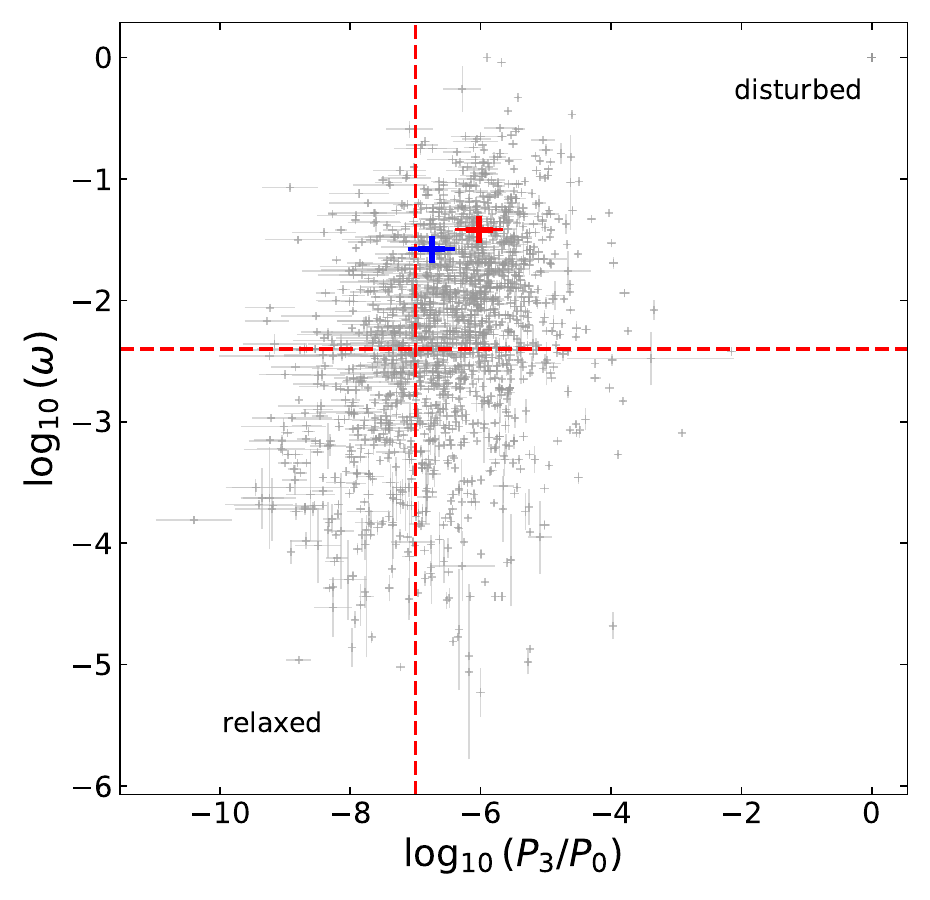}}
  }
  \caption{
  Distributions of galaxy clusters in different morphological-parameter planes. The comparison sample is taken from \citet{Yuan2022}. O19 and O28 are highlighted by blue and red symbols, respectively. The error bars indicate the quoted uncertainties. In the bottom left panel, the error bars are shown only in the $\log_{10}(\alpha)$ direction because no uncertainties are quoted for $\kappa$.}
  \label{fig:morphology_planes}
\end{figure*}

Figure~\ref{fig:profile_obs_vs_model} illustrates the determination of $\kappa$: we extracted one-dimensional elliptical surface brightness profiles from the observed image and the PSF-convolved best-fit two-dimensional elliptical $\beta$-model image. Using the same fitted centre, ellipticity, and position angle, we computed the average surface brightness in concentric elliptical annuli, flagging and excluding pixels occupied by other sources.

To assess the effect of the FXT PSF on the concentration measurements, we performed an additional analysis using PSF-deconvolved images. An effective PSF was constructed from the FXT-A and FXT-B PSFs, and Richardson--Lucy deconvolution was applied to the images. The concentration parameter was then recalculated after applying the same 30 kpc Gaussian smoothing used in the original analysis. The resulting $\log_{10}(c)$ values increased from $-0.655$ to $-0.608$ for O19 and from $-0.557$ to $-0.492$ for O28. Thus, the PSF causes a small underestimate of the concentration parameter when measured directly from the observed images. The values reported in Table~\ref{tab:global_properties} are those measured without PSF deconvolution.

Figure~\ref{fig:morphology_planes} shows the locations of O19 and O28 in several morphological parameter planes, superposed on the comparison sample from \citet{Yuan2022}. The dashed lines indicate the empirical separation between relaxed and disturbed clusters from \citet{Yuan2020}. The locations of O19 and O28 in the morphological parameter planes indicate that both clusters are dynamically disturbed, although neither lies among the most extreme systems. This is consistent with the spatial offsets between the X-ray emission and the galaxy distribution and agrees with the high incidence of dynamically unrelaxed systems reported among weak-lensing-selected clusters by \citet{Giles2015}.

\subsection{$L$--$M$ and $L$--$Y$ relations}
Several X-ray luminosities were derived to match the definitions used in the comparison samples and scaling relations. We estimated the luminosities by integrating the background-subtracted X-ray surface brightness profiles measured in the 0.5--2.0 keV band within the corresponding apertures. The resulting count rates were converted into luminosities using XSPEC and the best-fitting spectral models described in Sect.~\ref{sec:spectroscopy}. Within a fixed 300 kpc aperture, \(L_{300}\) was measured in the rest-frame 0.2--2.3 keV band for comparison with the first eROSITA All-Sky Survey (eRASS1) \(L_{300}\)--\(T_{300}\) relation. 
Within \(r_{500}\), the rest-frame 0.1--2.4 keV luminosity was measured for comparison with the ROSAT-ESO Flux-Limited X-ray (REFLEX)--Planck \(L_{\rm X}\)--\(Y_{500}\) relation, and the bolometric luminosity was derived in the rest-frame 0.01--100 keV band for comparison with bolometric \(L_{\rm X}\)--\(M_{500}\) relations. The statistical uncertainties in the integrated count rates were estimated using 1000 Monte Carlo realizations of the surface brightness profiles. In each realization, the surface brightness data points were independently drawn from Gaussian distributions with means equal to the measured values and standard deviations given by their statistical uncertainties. Each simulated profile was then integrated within the fixed aperture, and the standard deviation of the resulting count rates was adopted as the statistical uncertainty and propagated to the luminosities. For the bolometric luminosities, we additionally accounted for the uncertainty associated with the best-fitting temperature. The resulting values are listed in Table~\ref{tab:global_properties}.

\begin{figure}
  \centering
  \includegraphics[width=\linewidth]{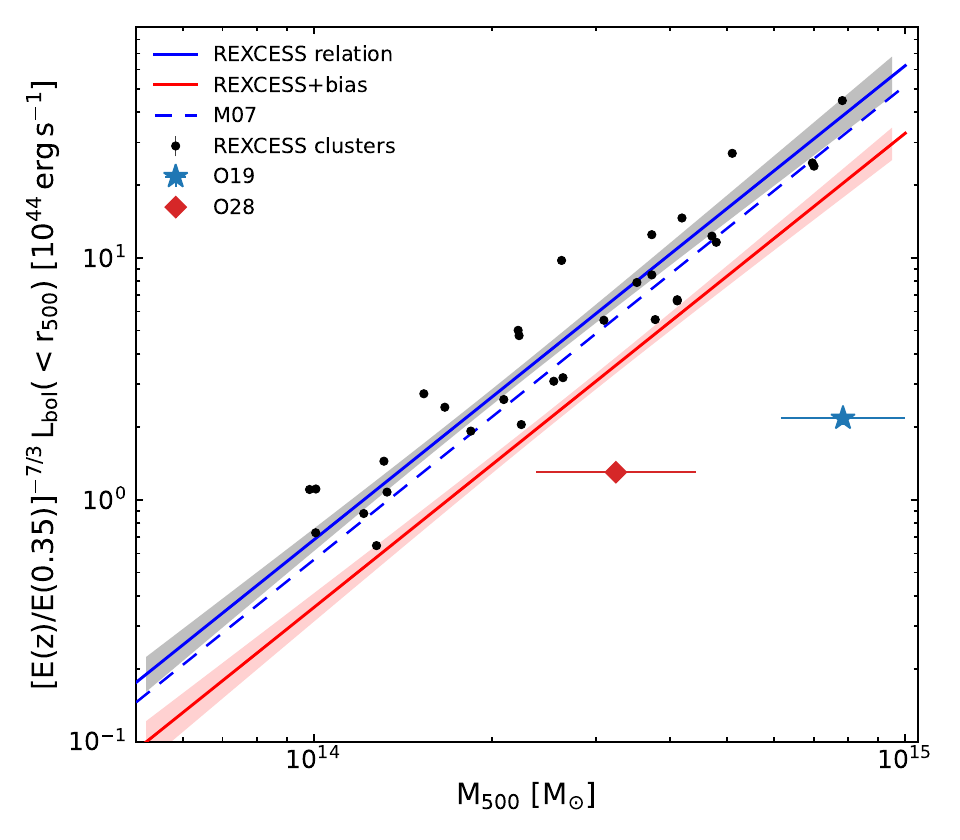}
  \caption{
  Bolometric \(L_{\rm X}-M_{500}\) relation for O19 and O28 compared with REXCESS. The black points are the REXCESS clusters from \citet{Pratt2009} (without mass errors because these are not reported), and the solid blue line and grey shaded region show the BCES orthogonal best-fitting relation and its approximate \(1\sigma\) uncertainty. The dashed blue line shows the \citet{Maughan2007} relation. The solid red line and shaded region show the relation corrected for a possible hydrostatic mass bias with \(1-b=0.72\). O19 and O28 are shown as blue and red symbols, respectively, with error bars indicating the 68\% confidence ranges of the bolometric luminosities. O19 and O28 are X-ray faint for their mass compared with X-ray-selected clusters.
  }
  \label{fig:L_M}
\end{figure}

Figure~\ref{fig:L_M} compares O19 and O28 with the bolometric \(L_{\rm X}-M_{500}\) relation of the X-ray-selected representative \textit{XMM-Newton} cluster structure survey (REXCESS) sample \citep{Pratt2009}, together with the relation from \citet{Maughan2007}, which was also based on an X-ray-selected sample. For their adopted \(M_{500}\) values, O19 and O28 lie below the mean REXCESS relation, with O19 showing the larger offset. Following \citet{Andreon2025b}, we also show a mass-bias-corrected relation with \(1-b=0.72\), where \(M_{\rm hydro}=(1-b)M_{\rm true}\). This correction accounts for hydrostatic mass bias and shifts the reference relation in the \(L_{\rm X}-M_{500}\) plane. Even after this correction, O19 and O28 remain below the relation, with O19 showing the larger offset. In particular, O28 and O19 are 2.2 and 5.7 combined-\(\sigma\) outliers. Instead, at fixed mass, they are 0.6 and 1.1 dex underluminous. These factors are much larger than the uncertainties associated with the statistical and systematic errors on the temperature. Furthermore, the independent eROSITA O19 temperature estimate agrees very well with our measurement, indicating that the low bolometric luminosity cannot be attributed to an incorrect temperature determination.

Therefore, O19 and O28 are X-ray faint for their mass compared to clusters in X-ray-selected samples. This further expands the population revealed by studies of clusters selected independently of their X-ray luminosity \citep{Andreon2016}. This confirms that X-ray-selected samples severely underrepresent such systems.

O19 is also an outlier in the Compton-\(Y\)--mass scaling relation \citep{Andreon2025a}. A measured low Compton-\(Y\) value can be due to an intrinsically low value or to millimetre sources filling the SZ decrement \citep{Dicker2021}. Its outlier status in the $L_{\rm X}$--$M$ plane confirms that its low Compton-\(Y\) signal is not due to undetected millimetre sources filling the SZ decrement.

We further tested the outlier nature of O19 and O28 by examining the relation between the X-ray luminosity and the integrated Compton parameter. The integrated Compton parameter traces the integrated thermal pressure. Since the thermal pressure is proportional to the electron density, whereas the X-ray luminosity scales as the square of the electron density, the integrated pressure is less centrally weighted than \(L_{\rm X}\). Therefore, the \(L_{\rm X}-Y_{\rm SZ}\) plane provides an additional diagnostic of whether the low X-ray luminosities of O19 and O28 are accompanied by similarly low integrated SZ signals or instead represent luminosity deficits at fixed integrated pressure.

\begin{figure}
  \centering
  \includegraphics[width=\linewidth]{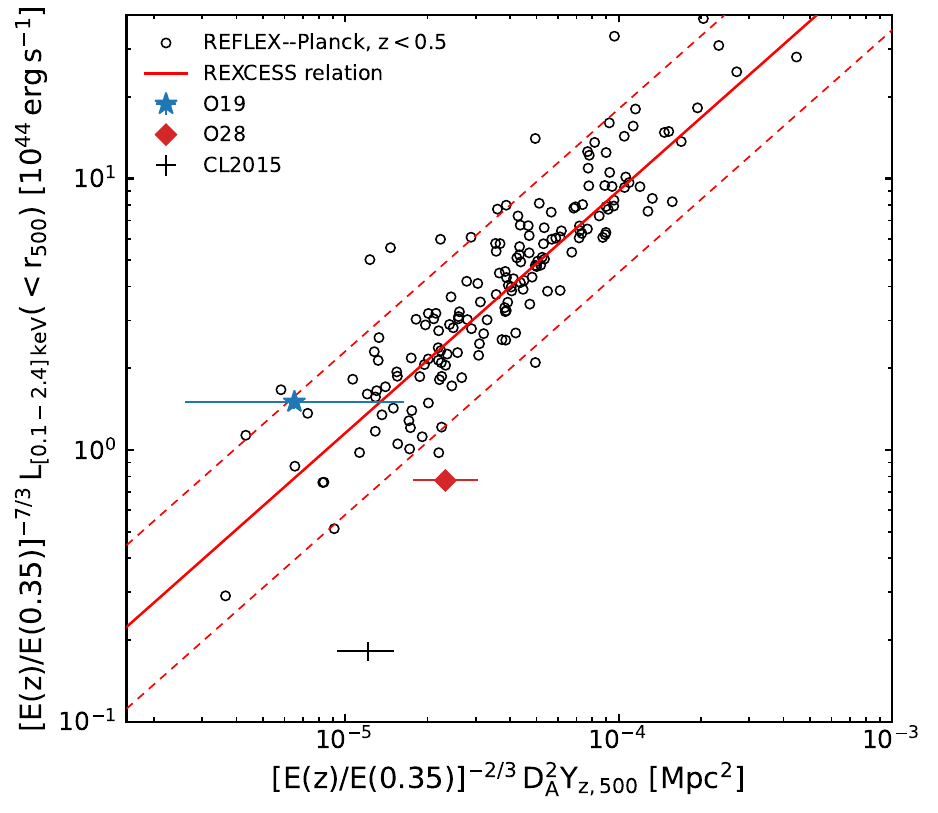}
  \caption{
  \(L_{\rm X}-Y_{500}\) relation for O19 and O28 compared with REFLEX--Planck clusters at \(z<0.5\). The open circles show the REFLEX--Planck clusters, the solid red line shows the REXCESS relation from \citet{Planck2011}, and the dashed red lines indicate a factor of two interval in \(L_{\rm X}\).
  O19 and O28 are shown as a blue star and a red diamond, respectively.
  The black cross marks CL2015, a low-concentration cluster with low X-ray luminosity for its mass studied by \citet{Andreon2019}. O28 shows an X-ray luminosity deficit relative to its integrated Compton-\(Y\).
  }
  \label{fig:Y_L}
\end{figure}

As shown in Fig.~\ref{fig:Y_L}, O19 lies close to the REFLEX--Planck relation, suggesting that its relatively low X-ray luminosity is accompanied by a correspondingly low integrated Compton-\(Y\) and not by a strong luminosity deficit at fixed SZ signal. This further indicates that the low Compton-\(Y\) signal of O19 is not primarily due to undetected millimetre sources filling the SZ decrement, but more likely reflects an intrinsically low integrated thermal pressure of its ICM. In contrast, O28 lies 0.35 dex, or a factor of 2.2, below the relation, indicating a lower \(L_{\rm X}\) for its integrated Compton-\(Y\). 

This suggests that the X-ray faintness of O28 might be more closely related to its gas-density structure, such as a weaker core or a less centrally concentrated ICM distribution, than to an equally depressed integrated pressure signal. CL2015 provides a more extreme reference case: its clear offset in the \(L_{\rm X}-Y_{\rm SZ}\) plane was interpreted as a consequence of its low concentration \citep{Andreon2019}. Compared with CL2015, O28 shows a smaller offset, suggesting that any similar gas-distribution effect, if present, is less extreme.

\subsection{Spectroscopic analysis}\label{sec:spectroscopy}
\begin{figure}
  \centering
  \includegraphics[width=0.92\columnwidth]{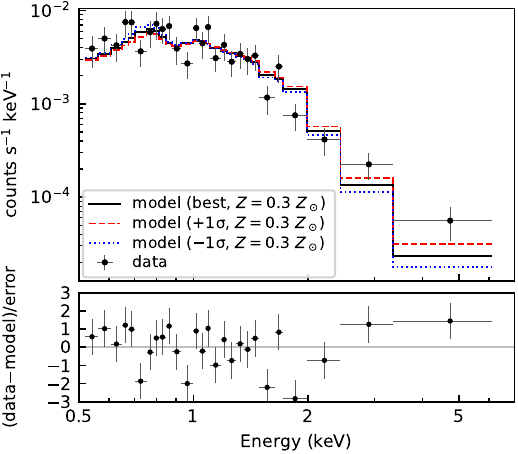}
  \includegraphics[width=0.92\columnwidth]{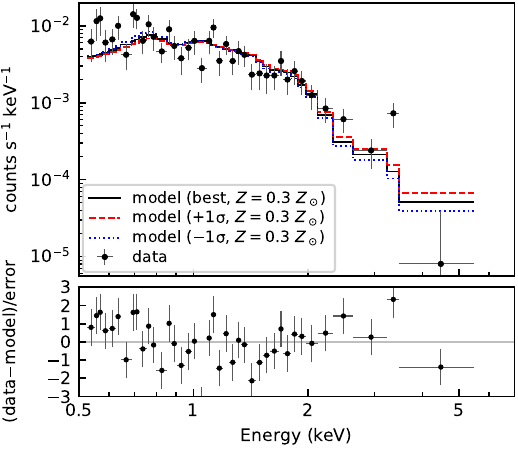}
  \includegraphics[width=0.92\columnwidth]{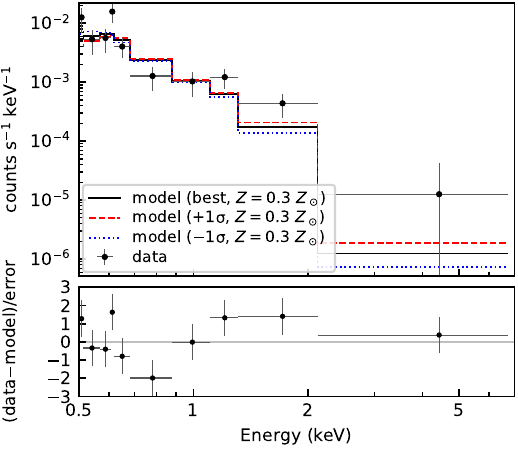}
  \caption{EP-FXT spectra and best-fit models of O19 in three radial bins, from the innermost to the outermost region from top to bottom. The upper panel of each spectrum shows the data and best-fit model, and the lower panel shows the residuals. EP-FXT spectra and best-fit models of O28 are shown in Appendix~\ref{app:O28_spectra}.
  }
  \label{fig:O19_0.5_7.0keV_freeze_spec}
\end{figure}

For the spectroscopic analysis, we extracted spectra in three annuli \((r/r_{500}<0.15,\ 0.15<r/r_{500}<0.5, and\ 0.5<r/r_{500}<1)\) after masking point sources. The spectra were fitted in the \(0.5\text{--}7~\mathrm{keV}\) band. In three annuli there are 270, 370, and 114 net counts for O19 and 127, 318, and 117 net counts for O28. The background contribution is small in the innermost and intermediate annuli and still moderate in the outer annulus (see Table~\ref{tab:o19_o28_fixZ03_ranges}). The spectra, best-fit models, and their uncertainties for O19 are shown in Fig.~\ref{fig:O19_0.5_7.0keV_freeze_spec}, while those for O28 are presented in Fig.~\ref{fig:O28_0.5_7.0keV_freeze_spec}. The best-fitting temperatures and normalizations, their uncertainties, \(\chi^2\) values, and degrees of freedom (dof) are reported in Table~\ref{tab:o19_o28_fixZ03_ranges}. The models fit the data well in all three radial bins. For the comparison analyses presented below, additional spectra were extracted within apertures matching the temperature definitions of the reference samples: within \(0.2\text{--}0.5r_{500}\) for the Local Cluster Substructure Survey (LoCuSS) \(T-M\) relation of \citet{Okabe2010}, within \(0.15\text{--}1.0r_{500}\) for the Weighing the Giants (WtG) \(T-M\) relation of \citet{Mantz2016}, within a fixed 300 kpc aperture for the \(L_{300}\)--\(T_{300}\) comparison with eRASS1, and within 500~kpc for comparison with the eFEDS temperature measurement of \citet{Liu2022}. Finally, for the purpose of plotting the radial profile with increased resolution, we also split the outermost annulus of the two clusters and the central annulus of O19. The corresponding projected temperatures are also listed in Table~\ref{tab:o19_o28_fixZ03_ranges}.

\begin{table}
\centering
\footnotesize
\setlength{\tabcolsep}{4pt}
\caption{Spectral fitting results with the abundance fixed at $Z=0.3\,Z_\odot$.}
\label{tab:o19_o28_fixZ03_ranges}
\renewcommand{\arraystretch}{1.2}
\begin{tabular}{lcccccc}
\hline
Region & $kT$ & norm & $\chi^2$ & dof & $p$-value & Bkg/Total \\
       & keV  & $10^{-5}$ &        &     &           & (\%) \\
\hline
\multicolumn{7}{l}{\textbf{O19}}\\
$<300$ kpc 
& $2.1^{+0.3}_{-0.2}$ 
& $25.6^{+1.3}_{-1.3}$ 
& 54.2 & 41 & 0.08 & 6 \\

$<500$ kpc
& $2.3^{+0.3}_{-0.2}$
& $33.5^{+1.5}_{-1.6}$
& 74.2
& 56
& 0.05
& 9.8 \\

$0.20$--$0.50r_{500}$ 
& $2.6^{+0.7}_{-0.5}$ 
& $13.6^{+1.1}_{-1.1}$ 
& 27.3 & 28 & 0.50 & 19 \\

$0.15$--$1.00r_{500}$ 
& $2.1^{+0.4}_{-0.3}$ 
& $26.2^{+1.5}_{-1.6}$ 
& 79.3 & 63 & 0.08 & 36 \\

$0.00$--$0.15r_{500}$ 
& $2.1^{+0.3}_{-0.2}$ 
& $15.3^{+1.0}_{-1.0}$ 
& 35.0 & 25 & 0.09 & 5 \\

$0.15$--$0.50r_{500}$ 
& $2.5^{+0.5}_{-0.3}$ 
& $20.2^{+1.3}_{-1.3}$ 
& 56.6 & 38 & 0.03 & 15 \\

$0.50$--$1.00r_{500}$ 
& $0.7^{+0.1}_{-0.1}$ 
& $6.1^{+1.3}_{-1.1}$ 
& 30.9 & 27 & 0.28 & 63 \\

$0.15$--$0.30r_{500}$
& $2.3^{+0.5}_{-0.3}$
& $14.0^{+1.0}_{-1.0}$
& 20.4
& 24
& 0.67
& 9.5 \\

$0.30$--$0.50r_{500}$
& $3.1^{+1.6}_{-0.8}$
& $6.1^{+0.8}_{-0.7}$
& 14.9
& 13
& 0.31
& 24.4 \\

$0.50$--$0.70r_{500}$
& $0.5^{+0.2}_{-0.2}$
& $2.9^{+3.7}_{-1.1}$
& 4.9
& 4
& 0.29
& 55.3 \\

$0.70$--$1.00r_{500}$
& $0.9^{+0.2}_{-0.1}$
& $3.2^{+0.7}_{-0.6}$
& 23.8
& 19
& 0.21
& 67.8 \\

\hline
\multicolumn{7}{l}{\textbf{O28}}\\

$<300$ kpc 
& $4.1^{+1.1}_{-0.7}$ 
& $25.0^{+1.7}_{-1.5}$ 
& 20.9 & 32 & 0.93 & 11 \\

$0.20$--$0.50r_{500}$ 
& $3.8^{+1.2}_{-0.8}$ 
& $20.3^{+1.6}_{-1.5}$ 
& 26.1 & 30 & 0.67 & 22 \\

$0.15$--$1.00r_{500}$ 
& $3.2^{+0.7}_{-0.6}$ 
& $35.7^{+2.5}_{-2.3}$ 
& 94.3 & 64 & 0.01 & 43 \\

$0.00$--$0.15r_{500}$ 
& $2.7^{+1.1}_{-0.6}$ 
& $11.4^{+1.2}_{-1.1}$ 
& 10.2 & 11 & 0.51 & 5 \\

$0.15$--$0.50r_{500}$ 
& $4.4^{+1.5}_{-1.0}$ 
& $24.7^{+1.7}_{-1.6}$ 
& 42.8 & 35 & 0.17 & 21 \\

$0.50$--$1.00r_{500}$ 
& $1.3^{+0.4}_{-0.2}$ 
& $9.2^{+1.7}_{-1.5}$ 
& 31.8 & 30 & 0.38 & 67 \\

$0.50$--$0.70r_{500}$
& $1.9^{+1.5}_{-0.5}$
& $4.7^{+1.0}_{-0.9}$
& 8.2
& 10
& 0.61
& 51.3 \\

$0.70$--$1.00r_{500}$
& $1.1^{+0.2}_{-0.2}$
& $4.1^{+1.1}_{-1.0}$
& 11.0
& 18
& 0.89
& 75.4 \\

\hline
\end{tabular}

\tablefoot{Uncertainties are $1\sigma$ (68\%) single-parameter errors. The $p$ value is the probability of larger $\chi^2$ under the null hypothesis that the model fit the data. The Bkg/Total column gives the ratio of background counts to total counts in each radial bin or aperture.}
\end{table}

For both clusters, the innermost radius, $0.15r_{500}$, corresponds to $32.7''$ for O19 and $30.7''$ for O28, which is larger than the FXT PSF half-power diameter (HPD) of $30''$. The spectra were fitted in XSPEC with an absorbed astrophysical plasma emission code (APEC) model \citep{Smith2001}, adopting the solar abundance table from \citet{Anders1989}. The Galactic hydrogen column density was fixed at $N_{\mathrm H}=5.52\times10^{20} \mathrm{cm^{-2}}$ for O19 and $N_{\mathrm H}=4.77\times10^{20} \mathrm{cm^{-2}}$ for O28, based on the Galactic values from \citet{Willingale2013}\footnote{\url{https://www.swift.ac.uk/analysis/nhtot/}.}. The redshift was fixed to the cluster value, while the temperature \(kT\), metal abundance, and normalization were allowed to vary. We adopted a flat-weighting assumption for the ancillary response file (ARF) calculation, that is, we assumed that the X-ray emission within each extraction region was spatially uniform. ARFs were generated with the EP-FXT response tool \texttt{fxtarfgen} with \texttt{extend} set to 1 to account for the extended nature of the source, thereby more accurately capturing the spatial distribution of the emission within each region. The spectral counts were grouped to a minimum of ten per bin and were fitted with the XSPEC spectral package using the modified C-statistic. 

The metallicity is poorly constrained by our data: in the \(r<0.5\,r_{500}\) aperture, where there are 641 net counts for O19 and 460 for O28, we found \(Z = 0.2^{+0.2}_{-0.1}\,Z_\odot\) for O19, and a 1\(\sigma\) upper limit \(Z < 0.5\,Z_\odot\) for O28. The metallicity determinations did not improve when we adopted a different aperture, and they are robust to the choice of the location of the background region. Given the large uncertainties and the consistency with \(Z=0.3\,Z_\odot\), we fixed the abundance to \(0.3\,Z_\odot\) in all subsequent fits. We assessed the sensitivity of the projected temperatures to several analysis choices. Varying the extraction centre, allowing the metallicity to be free, and adopting alternative background regions all produced temperatures consistent with the fiducial values within the statistical uncertainties, including for the outermost bin, where the background contribution is largest. Given the broad radial binning, PSF-induced photon mixing is not expected to significantly affect the projected temperatures or the overall temperature profile. 

The systematic uncertainties in the temperature measurements are negligible compared to the statistical uncertainties. The choice of the solar abundance table (\citealt{Anders1989} or \citealt{Lodders2003}) changes the temperature by only $\sim0.1$~keV. Our temperature measurement within 500~kpc also agrees very well with the eFEDS determination for the same cluster \citep{Liu2022}, while the $\sim2$~keV temperature measured for the Virgo cluster with FXT agrees with the \textit{XMM-Newton} measurement \citep{Zheng2025}. Even the calibration offset reported by \citet{Migkas2024} between eROSITA and \textit{XMM-Newton}/\textit{Chandra} would introduce a systematic uncertainty of only $\sim0.1$~keV, which is below our statistical uncertainties and insufficient to alter any of our conclusions.

\subsection{$T$--$M$ and $L$--$T$ relations}
\begin{figure}
  \centering
  \includegraphics[width=\linewidth]{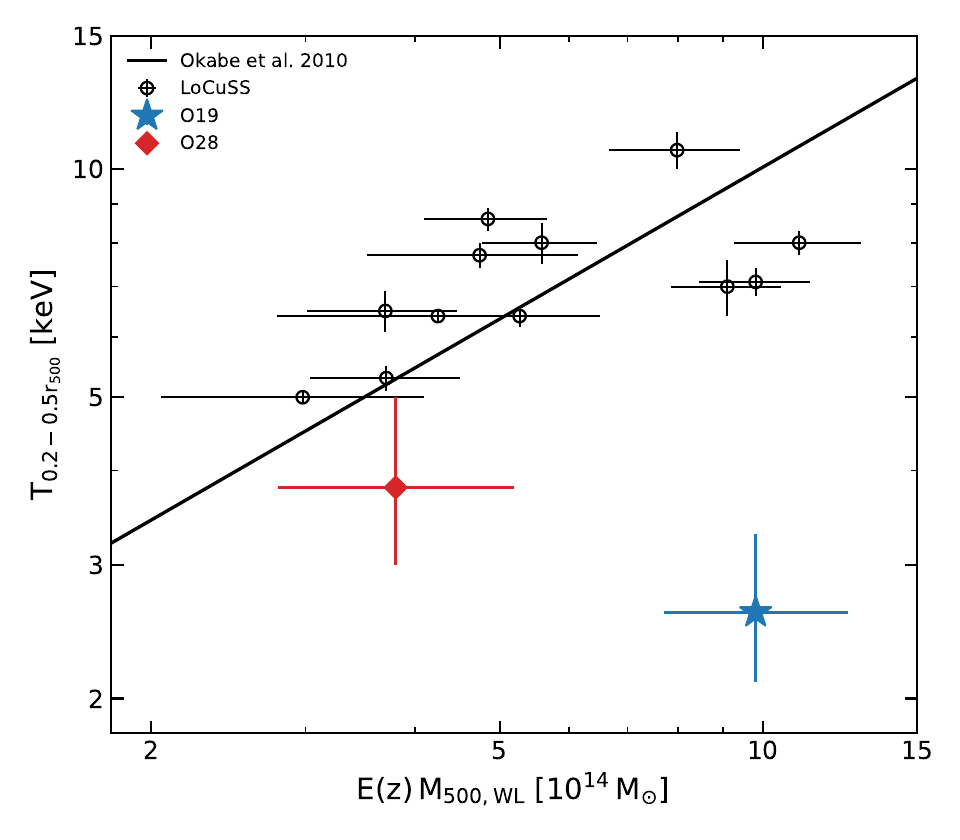}
  \caption{Comparison of O19 and O28 in the \(T_{0.2-0.5r_{500}}\)--\(E(z)M_{500,\rm WL}\) plane with the weak-lensing-calibrated LoCuSS relation of \citet{Okabe2010}. The open black circles show the LoCuSS clusters, and the black line shows the best-fitting relation. O19 and O28 are shown as a blue star and a red diamond, respectively. The $\sim2$ keV temperature of O19 is confirmed by independent X-ray spectroscopic data. O19 is a more massive member of the population of low-\(T\), high-\(M\) clusters absent in ICM-selected samples and first identified in samples selected independently of X-ray luminosity in \citet{Andreon2022}.}
  \label{fig:T-Mwl_2010locuss}
\end{figure}

\begin{figure}
  \centering
  \includegraphics[width=\linewidth]{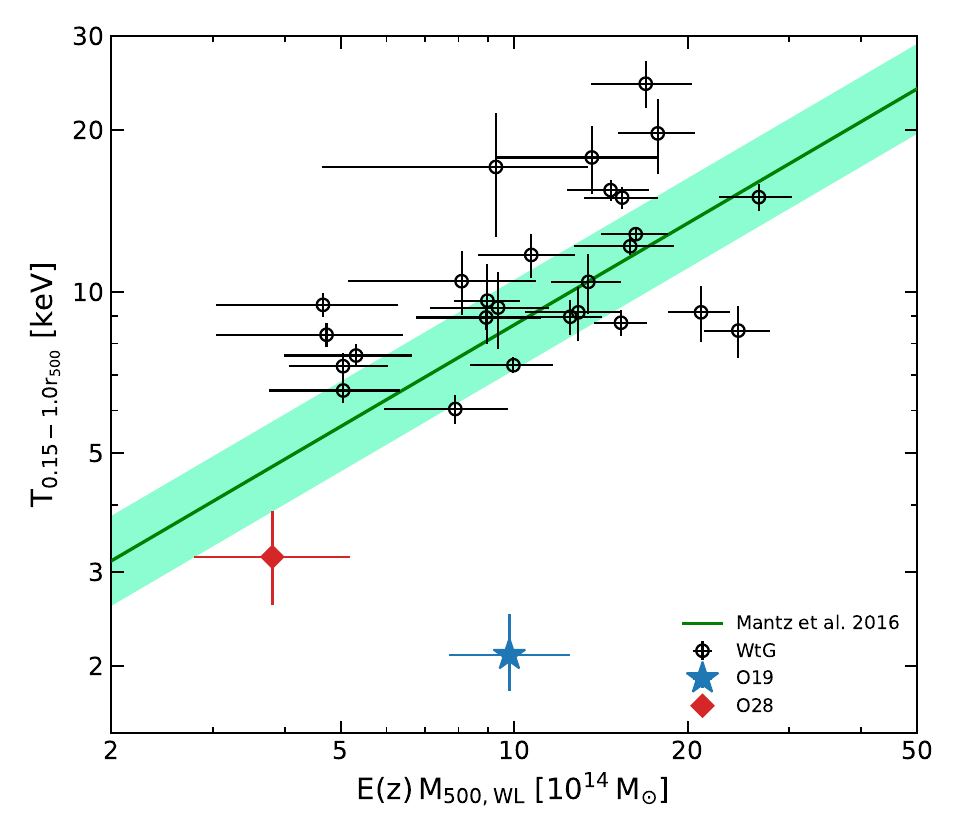}
  \caption{Comparison of O19 and O28 in the \(T_{0.15-1.0r_{500}}\)--\(E(z)M_{500,\rm WL}\) plane with the WtG relation of \citet{Mantz2016}. The open black circles show the WtG clusters, and the green line and shaded region show the best-fitting relation and its 68.3\% predictive interval. O19 and O28 are shown as a blue star and a red diamond, respectively. The $\sim2$ keV temperature of O19 is confirmed by independent X-ray spectroscopic data. O19 is a more massive member of the population of low-\(T\), high-\(M\) clusters absent in ICM-selected samples and first identified in samples selected independently of X-ray luminosity in \citet{Andreon2022}. }
  \label{fig:T-Mwl_wtg}
\end{figure}

Figs.~\ref{fig:T-Mwl_2010locuss} and \ref{fig:T-Mwl_wtg} compare O19 and O28 with weak-lensing-calibrated \(T-E(z)M_{500,\rm WL}\) relations from the LoCuSS sample of \citet{Okabe2010} and the WtG sample of \citet{Mantz2016}, respectively. In Fig.~\ref{fig:T-Mwl_2010locuss}, black open circles show the LoCuSS clusters and the black line shows the best-fitting relation. In Fig.~\ref{fig:T-Mwl_wtg}, black open circles show the WtG clusters, while the green line and shaded region show the best-fitting relation and its 68.3\% predictive interval. Taken together, these two comparisons show that O19 is a clear low-temperature outlier for its weak-lensing mass, while O28 lies closer to the comparison relations but still tends to fall below them. Therefore, the mass selection combined with SZ vetting used to identify O19 uncovers another low-$T$, high-$M$ cluster missed by X-ray-selected samples, extending to higher masses the population first identified in samples selected independently of their X-ray luminosity \citep{Andreon2022}.

\begin{figure}
  \centering
  \includegraphics[width=\linewidth]{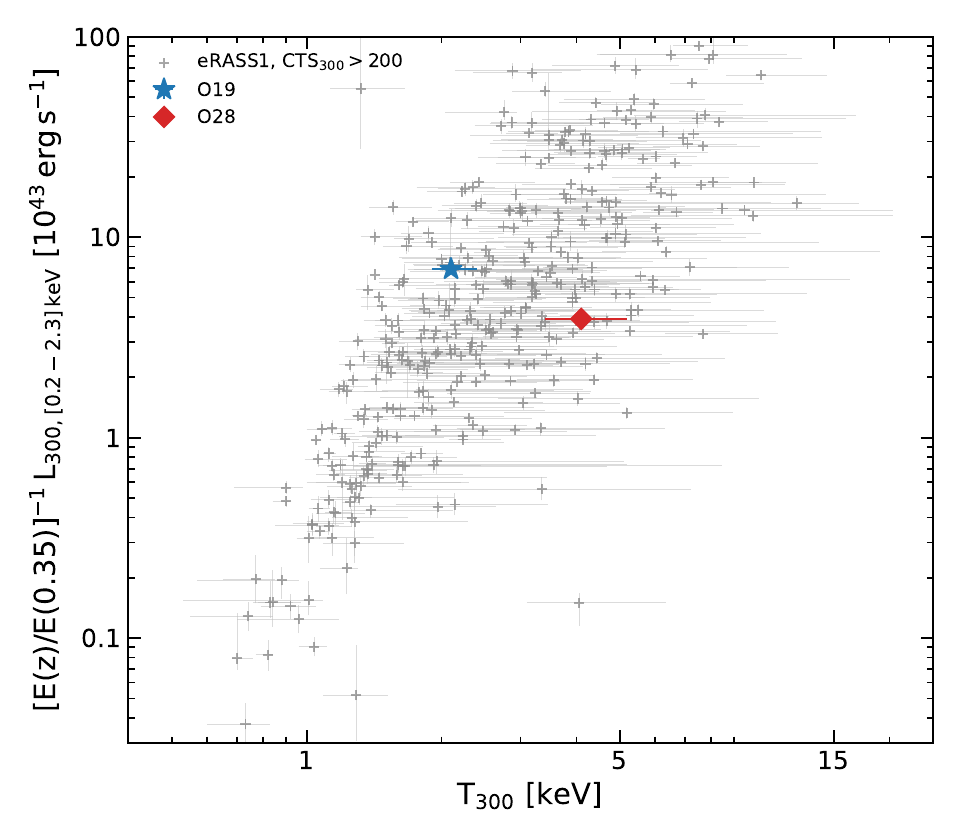}
  \caption{
  Self-similar evolution-corrected \(L_{300}\)--\(T_{300}\) relation. The grey points show the eRASS1 comparison sample from \citet{Bulbul2024}, selected with \(CTS_{300}>200\) to ensure more reliable temperature measurements. O19 and O28 are shown as a blue star and a red diamond, respectively.}
  \label{fig:erosita_l_T}
\end{figure}

Figure~\ref{fig:erosita_l_T} presents the $L_{300}$--$T_{300}$ relation of the eRASS1 cluster sample from \citet{Bulbul2024}, selected with $CTS_{300}>200$ to ensure more reliable temperature measurements. O19 and O28 both lie within the main distribution of the eRASS1 comparison sample, indicating that their 300 kpc aperture X-ray luminosities are broadly consistent with clusters at similar temperatures. This behaviour is expected \citep{Andreon2022}: the X-ray luminosity and temperature are dominated by photons from small radii and are strongly affected by gas physics. In contrast, the mass is dominated by dark matter at large radii. Therefore, clusters can appear consistent in the $L_{\rm X}$--$T$ plane while still being outliers in scaling relations involving mass.

\subsection{$f_{\rm gas}$--$M$ relation}
\begin{figure}
  \centering
  \includegraphics[width=\linewidth]{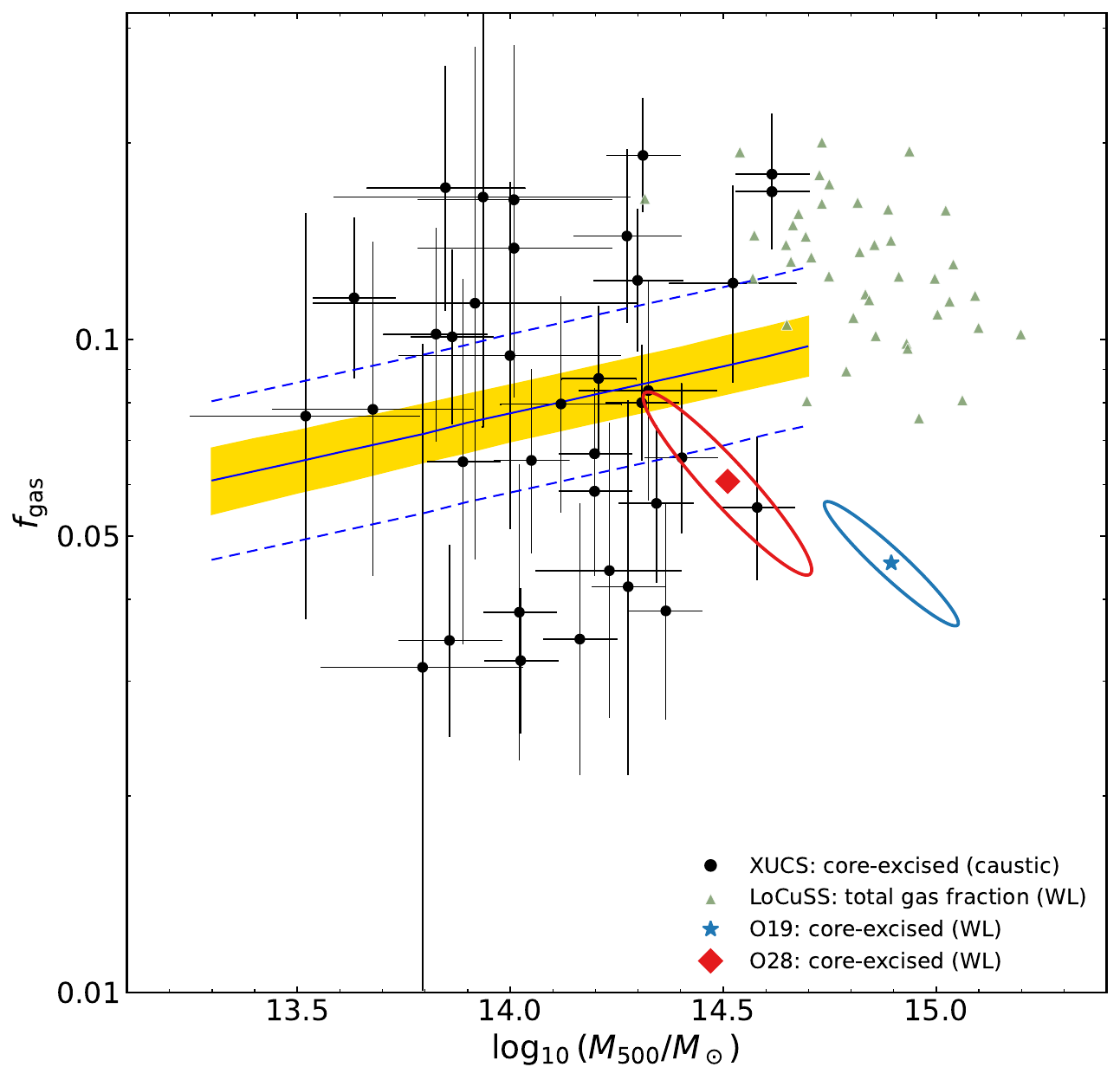}
  \caption{ 
  Gas fraction--total mass comparison of O19 and O28 with the XUCS \citep{Andreon2017} and LoCuSS \citep{Mulroy2019} samples.
  The blue star and red diamond represent O19 and O28, respectively, with ellipses enclosing 68\% of their paired Monte Carlo realizations. The black circles and green triangles represent XUCS and LoCuSS clusters, respectively. The solid line, shaded region, and dashed lines indicate the XUCS mean relation, its 68\% uncertainty, and $\pm1\sigma$ intrinsic scatter, respectively \citep{Andreon2017}.}
  \label{fig:XUCS_O19_O28_LoCuSS}
\end{figure}

Fig.~\ref{fig:XUCS_O19_O28_LoCuSS} shows the location of O19 and O28 in the gas fraction--total mass plane, compared with the X-ray Unbiased Cluster Survey (XUCS) \citep{Andreon2017} and the LoCuSS sample \citep{Mulroy2019}. For O19, O28, and XUCS, we used the core-excised gas fraction, defined as the gas mass within the spherical shell from $0.15r_{500}$ to $r_{500}$ divided by the total mass within $r_{500}$. The total masses of the XUCS clusters were estimated using the caustic method, whereas weak-lensing masses were adopted for O19 and O28. The LoCuSS sample also has weak-lensing mass measurements, but its gas fractions correspond to the total gas mass within $r_{500}$ and are therefore shown for reference. For O19 and O28, we accounted for the covariance between weak-lensing mass and gas fraction by recalculating the gas fraction for each Monte Carlo realization of the weak-lensing mass. 

O19 and O28 both lie below the mean XUCS $f_{\rm gas}$--$M_{500}$ relation. Their gas fractions are nevertheless within the broad distribution observed in XUCS and are comparable to those of the low-$f_{\rm gas}$ XUCS clusters \citep{Andreon2017}. Thus, O19 and O28 have low gas fractions for their masses, but are not more extreme than the gas-poor systems already present in XUCS.

This is consistent with the $L_{\rm X}$--mass analysis, since gas content and X-ray luminosity are theoretically expected to co-vary at fixed total mass \citep[e.g.][]{Arnaud1999}, as also observed by \citet{Andreon2017}.

\subsection{The radial temperature profiles}
\begin{figure}
  \centering
  \includegraphics[width=\linewidth]{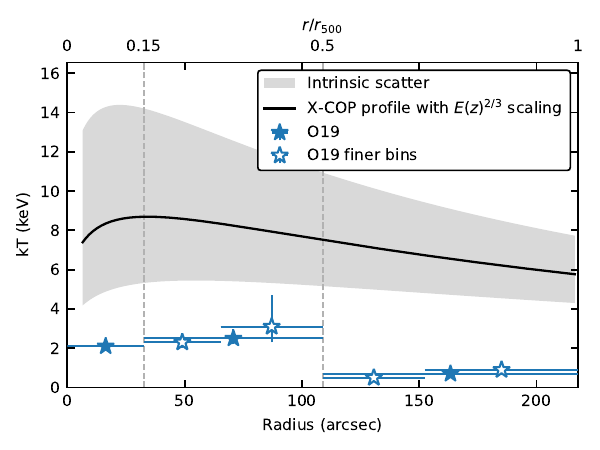}
  \caption{
  Projected temperature profile of O19. The blue stars show the EP-FXT measurements, with filled and open symbols representing the original
  and finer radial bins, respectively. The solid black curve and grey shaded region show the XMM Cluster Outskirts Project (X-COP) mean profile and its intrinsic scatter, respectively. The vertical dashed lines mark \(0.15r_{500}\), \(0.5r_{500}\), and \(r_{500}\). The measured temperatures of O19 are lower than the X-COP reference profile at all radii.}
  \label{fig:O19_kT_freeze}
\end{figure}

\begin{figure}
  \centering
  \includegraphics[width=\linewidth]{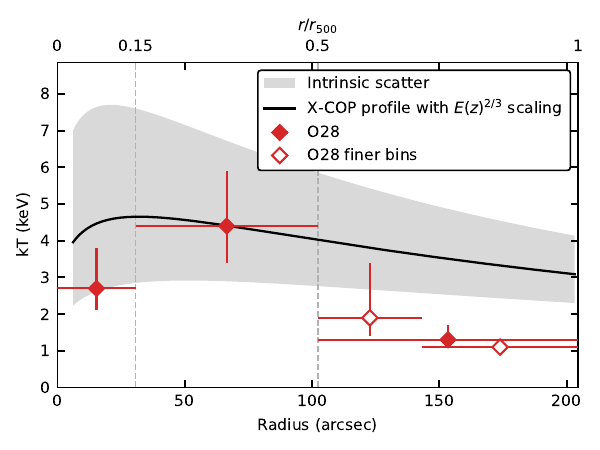}
  \caption{
  Same as Fig.~\ref{fig:O19_kT_freeze}, but for O28. The EP-FXT measurements of O28 are broadly consistent with the X-COP reference profile within the uncertainties, except for the outermost radial bin.}
  \label{fig:O28_kT_freeze}
\end{figure}

The temperature profiles of O19 and O28 are shown in Fig.~\ref{fig:O19_kT_freeze} and Fig.~\ref{fig:O28_kT_freeze}. We compared them with the mean universal temperature profile and its intrinsic \(\pm1\sigma\) scatter for massive clusters reported by \citet{Ghirardini2019}, based on an SZ-selected sample. For O28, the temperature profile is broadly consistent with the universal relation within its intrinsic scatter, although the temperatures in the outer regions tend to be lower. In contrast, O19 lies systematically below the universal profile at all sampled radii based on the SZ-selected sample. This offset is mainly a normalization effect. For the adopted \(M_{500}\), the characteristic temperature expected from the mass--temperature scaling is \(T_{500}=8.7\)~keV \citep{Ghirardini2019}, which is substantially higher than the temperatures measured from our spectra. Consequently, the universal profile normalized by this \(T_{500}\) predicts temperatures that are systematically higher than observed. Similar to the interpretation proposed for CL2015 by \citet{Andreon2019}, this discrepancy does not necessarily imply an anomalous radial temperature profile. It instead suggests that the observed temperature normalization is lower than expected for the adopted mass scale. Therefore, O19 is best interpreted as having a low temperature normalization relative to its adopted \(M_{500}\), rather than an unusual temperature profile shape.

\section{Conclusions}
We presented follow-up EP-FXT X-ray observations of two gravity-selected galaxy clusters, O19 and O28. O19 was selected as an outlier of the Compton-\(Y\)--mass scaling relation \citep{Andreon2026}, while O28 was selected as a possible outlier of an X-ray luminosity--mass relation based on preliminary eROSITA results (Andreon et al., in preparation). The total effective exposures, combining FXT-A and FXT-B, are 50.7 ks for O19 and 27.7 ks for O28. The EP-FXT data were used to measure X-ray morphology, luminosities in several apertures and energy bands, and projected temperatures in different radial ranges, which were then compared with scaling relations from the literature.

The optical images and X-ray morphological analysis indicate that both systems show signs of dynamical disturbance, with the X-ray emission manifestly not being co-centred with the galaxy distribution. The X-ray morphological parameters also place both systems in the disturbed region, suggesting that neither O19 nor O28 is a typical relaxed cluster.

In the bolometric \(L_{\rm X}-M_{500}\) plane, O19 and O28 are underluminous compared with X-ray-selected samples, with O19 showing the larger offset. The absence, or severe underrepresentation, of such systems in X-ray-selected samples reinforces the view that ICM-based selection provides a biased view of the galaxy-cluster population. Even allowing for a hydrostatic mass bias of \(M_{\rm hydro}=0.72M_{\rm true}\), O19 and O28 remain underluminous, indicating that their low X-ray luminosities are unlikely to be explained solely by a plausible hydrostatic mass-bias correction. The $f_{\rm gas}$--$M$ analysis further confirms that O19 and O28 have low gas fractions for their masses, although they are not more extreme than the gas-poor clusters in the XUCS sample. The faintness of O19 for its mass also confirms that its low Compton-\(Y\) signal does not arise from millimetre sources that fill the SZ decrement. 

The \(L_{\rm X}-Y_{500}\) comparison showed different offsets for the two systems. O19 lies close to the REFLEX--Planck relation, suggesting that its relatively low X-ray luminosity is accompanied by a correspondingly low integrated Compton-\(Y\), which again confirms the non-contamination of its SZ signal. Instead, O28 shows a rather strong luminosity deficit at fixed SZ signal, suggesting that its X-ray faintness is more likely related to the gas-density structure, such as a weaker core or a less centrally concentrated ICM distribution, rather than to a globally depressed integrated pressure signal. The luminosity deficit of O28 at fixed SZ signal is qualitatively similar to, although less pronounced than, that observed in the low-concentration cluster CL2015 \citep{Andreon2019}.

For its mass, the radial temperature profile of O19 is systematically lower than the universal temperature profile of SZ-selected clusters. A similar low-temperature offset was found for integrated temperatures when compared with ICM-selected samples at the same weak-lensing mass. O28 is less extreme, but it also tends towards the low-temperature side in the \(T-M_{\rm WL}\) plane.

In the \(L_{\rm X}-T\) plane, both clusters are broadly consistent with the comparison relation, indicating that their X-ray luminosities and temperatures are low in a mutually consistent way. Their consistency in this plane, even though they are outliers in planes involving mass, is expected \citep{Andreon2022}: $T$ and $L_{\rm X}$ are strongly affected by gas thermodynamics and are dominated by photons from small radii, whereas $M$ is dominated by dark matter at large radii. 

Overall, O19 and O28 are morphologically disturbed, show spatial offsets, and are X-ray faint for their mass compared with X-ray-selected clusters, although neither lies among the most morphologically extreme systems. Equivalently, they are two examples of clusters largely lacking from X-ray-selected cluster samples, adding to the still small number of published examples of this class. They differ from each other, however: O19 provides the clearest case, with a low $L_{\rm X}$, integrated Compton-\(Y\), and temperature for its adopted $M_{500}$, while O28 shows less extreme temperature and SZ offsets. Follow-up X-ray observations of these two shear-selected clusters with weak ICM signatures therefore reveal dynamically disturbed systems with thermodynamic properties that challenge the prevailing picture derived from ICM-selected samples.

\begin{acknowledgements}
This work is based on the data obtained with \textit{Einstein} Probe, a space mission supported by the Strategic Priority Program on Space Science of Chinese Academy of Sciences, in collaboration with the European Space Agency, the Max-Planck-Institute for extraterrestrial Physics (Germany), and the Centre National d'Etudes Spatiales (France). We would like to thank Prof. Weimin Yuan, Jingwei Hu, Hui Sun and the staff at the \textit{Einstein} Probe Science Center (EPSC) for their great support in observation scheduling. Part of this work was supported by \emph{ESO}, project number Ts~17/2--1. SA acknowledges INAF grant “Characterizing the newly discovered clusters of low surface brightness” and PRIN-MIUR grant 20228B938N “Mass and selection biases of galaxy clusters: a multi-probe approach”, the latter funded by the European Union Next generation EU, Mission 4 Component 1 CUP C53D2300092 0006. This work has been supported by National Key R\&D Program of China (No. 2025YFF0511104), and the Strategic Priority Program on Space Science of Chinese Academy of Sciences (No. E02212A02S).
\end{acknowledgements}

\bibliography{ref}{}
\bibliographystyle{aa}

\begin{appendix}

\section{X-ray spectra of O28}
\label{app:O28_spectra}

\begin{figure}[H]
  \centering
  \includegraphics[width=0.92\columnwidth]{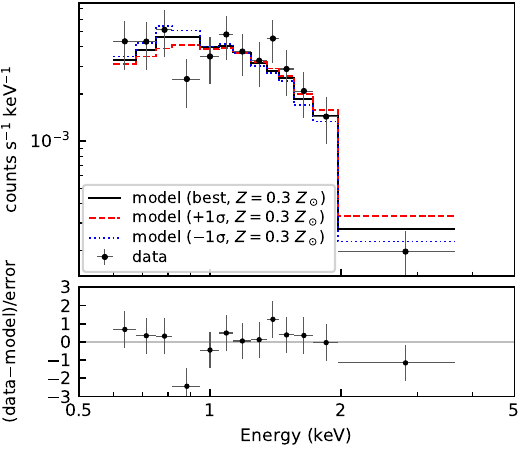}
  \includegraphics[width=0.92\columnwidth]{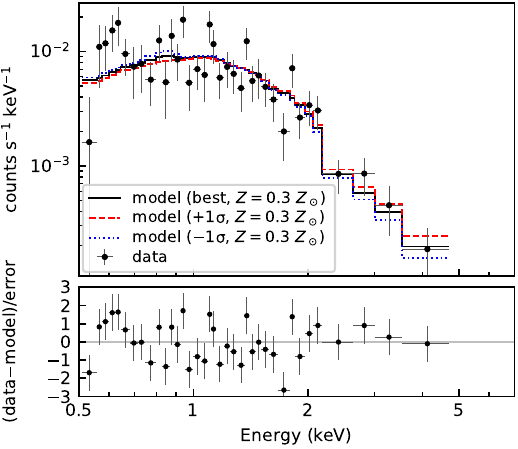}
  \includegraphics[width=0.92\columnwidth]{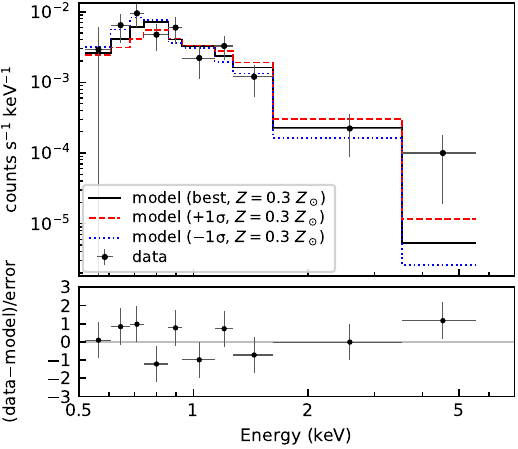}
  \caption{
    Same as Fig.~\ref{fig:O19_0.5_7.0keV_freeze_spec}
    but for O28.
  }
  \label{fig:O28_0.5_7.0keV_freeze_spec}
\end{figure}

\end{appendix}

\end{document}